\documentclass[aps,pre,reprint,amsmath,amssymb,longbibliography,floatfix,raggedbottom]{revtex4-2}
\usepackage[T1]{fontenc}
\usepackage{amsthm}
\usepackage{graphicx}
\usepackage{xcolor}
\usepackage{tikz}
\definecolor{figgray}{HTML}{DDDDDD}
\definecolor{figblue}{HTML}{0072B2}
\definecolor{figorange}{HTML}{D55E00}
\usepackage[colorlinks=true,linkcolor=blue!55!black,citecolor=blue!55!black,urlcolor=blue!55!black]{hyperref}
\newtheorem{theorem}{Theorem}
\newtheorem{proposition}{Proposition}
\newtheorem{lemma}{Lemma}
\newtheorem{corollary}{Corollary}
\newcommand{\PP}{\mathbb P}
\newcommand{\EE}{\mathbb E}
\newcommand{\bd}{\partial}
\newcommand{\cA}{\mathcal A}
\newcommand{\cC}{\mathcal C}
\newcommand{\ff}{\mathrm f}
\newcommand{\fr}{\mathrm{fr}}
\newcommand{\iso}{\mathrm{iso}}

\begin{document}
\title{Local order without bulk magnetization on self-similar carpet graphs}
\author{Zhongpu Qiu}
\affiliation{School of Systems Science, Beijing Normal University, Beijing 100875, China}
\email{slszqzp@outlook.com}
\author{Hongxia Hao}
\affiliation{Shanghai Artificial Intelligence Laboratory, Shanghai 200433, China}
\author{Jingfang Fan}
\affiliation{School of Systems Science, Beijing Normal University, Beijing 100875, China}
\email{slszqzp@outlook.com}
\author{Jiazhen Liu}
\affiliation{Intelligent Complex Systems Theory and Key Technology Laboratory, Fudan University, Shanghai 200433, China}
\email{liujiazhen@fudan.edu.cn}
\date{\today}
\begin{abstract}
Mandelbrot proposed that a self-similar lattice supports a low-temperature ferromagnet if and only if it is infinitely ramified. We investigate this criterion for the Ising model on generalized Sierpiński carpets generated by a finite square pattern with a complete outer frame, with spins on the corners of the retained squares, and distinguish between pointwise and bulk ordering. The frame forms an infinitely ramified skeleton, so every fixed site orders at sufficiently low temperature for every such pattern. Bulk order is decided by a finite geometric check: whether the retained squares of the pattern are connected through shared sides. If they are, the spontaneous magnetization is positive at low temperature. If they are not, connected blocks of unbounded size are separated from the rest of the graph by a bounded number of bonds at a positive density of scales. The bulk absolute magnetization then vanishes with an explicit power-law upper bound in the volume, the spontaneous magnetization is zero at every positive temperature, and the zero-field susceptibility diverges below a finite threshold temperature. These results establish a precise geometric criterion for bulk ferromagnetic order and reveal how hierarchical connectivity bottlenecks separate local symmetry breaking from macroscopic thermodynamic ordering.
\end{abstract}
\maketitle
\raggedbottom
\section{Introduction}
The geometry of the underlying graph plays a fundamental role in determining whether a ferromagnet orders at low temperature. On the hypercubic lattice $\mathbb Z^d$ the answer depends only on the dimension: the Ising model has spontaneous magnetization at low temperature for $d\ge2$ and none for $d=1$~\cite{FriedliVelenik2017}. Many systems of interest live instead on graphs without translation invariance, such as fractals used to model disordered media, and there a single dimension does not decide the question. Gefen, Mandelbrot, and Aharony showed that fractals of equal fractal dimension can behave differently at criticality, and that topological properties such as connectivity and ramification control the outcome~\cite{GefenMA1980}. For general graphs, no topological condition that is both necessary and sufficient for spontaneous magnetization is known~\cite{CampariCassi2010,Cassi2024}.

For self-similar lattices, Mandelbrot proposed such a condition: a low-temperature ferromagnet exists if and only if the lattice is infinitely ramified, meaning that arbitrarily large connected regions cannot be isolated by cutting a bounded number of bonds~\cite{Mandelbrot1983}. For finitely ramified fractals such as the Sierpi\'nski gasket, exact and renormalization analysis confirmed the absence of ordering~\cite{GefenMA1980,GefenAM1983,GefenASM1984}. For infinitely ramified carpets, the same series predicted ordering at low temperature by approximate renormalization~\cite{GefenAM1984}, and rigorous confirmation for the classical carpet came later~\cite{Vezzani2002}. However, in spatially inhomogeneous systems, infinite ramification raises a fundamental physical question: does the geometry that supports ordering at individual sites necessarily sustain macroscopic ferromagnetic order? On a translation-invariant lattice the question does not arise, because every site sees the same environment. On an inhomogeneous graph the magnetization at a fixed site, its infimum over sites, and its volume average are distinct order parameters, and they need not vanish together~\cite{Matsuda1974}.

The ingredients of this separation are each represented in the literature. Matsuda showed that the Ising model on growing Cayley trees can have vanishing spontaneous magnetization per spin with divergent susceptibility~\cite{Matsuda1974}, and Hinczewski studied singular field response and algebraic order on a deterministic fractal modular network~\cite{Hinczewski2007}. The general-graph magnetization problem was formulated by Campari and Cassi~\cite{CampariCassi2010}; separability, a complementary mechanism for the absence of bulk order, is treated in Refs.~\cite{CampariThesis2011,CampariCassi2011}.

For carpets, Shinoda established percolation transitions~\cite{Shinoda2002,Shinoda2012}, Vezzani proved low-temperature Ising magnetization on the classical carpet by a Peierls argument~\cite{Vezzani2002} and related spontaneous magnetization to percolation on the average~\cite{VezzaniAverage2004}, and Higuchi and Wu established uniform supercritical connectivity~\cite{HiguchiWu2008}. Isoperimetric estimates for carpets were developed by Osada and by Barlow and Bass~\cite{Osada1990,BarlowBass1999}, and sharp profiles under regularity and sparse-row assumptions by Gibson and Pivarski~\cite{GibsonPivarski2010}, whose graphical discretization uses cell centers. Local and global critical exponents on the classical carpet were computed in Ref.~\cite{Genzor2023}, and critical temperatures from periodic approximations in Ref.~\cite{Zinati2026}; we classify whether ordering exists rather than compute its temperature.

\begin{figure*}[t]
\centering
\includegraphics[width=\textwidth]{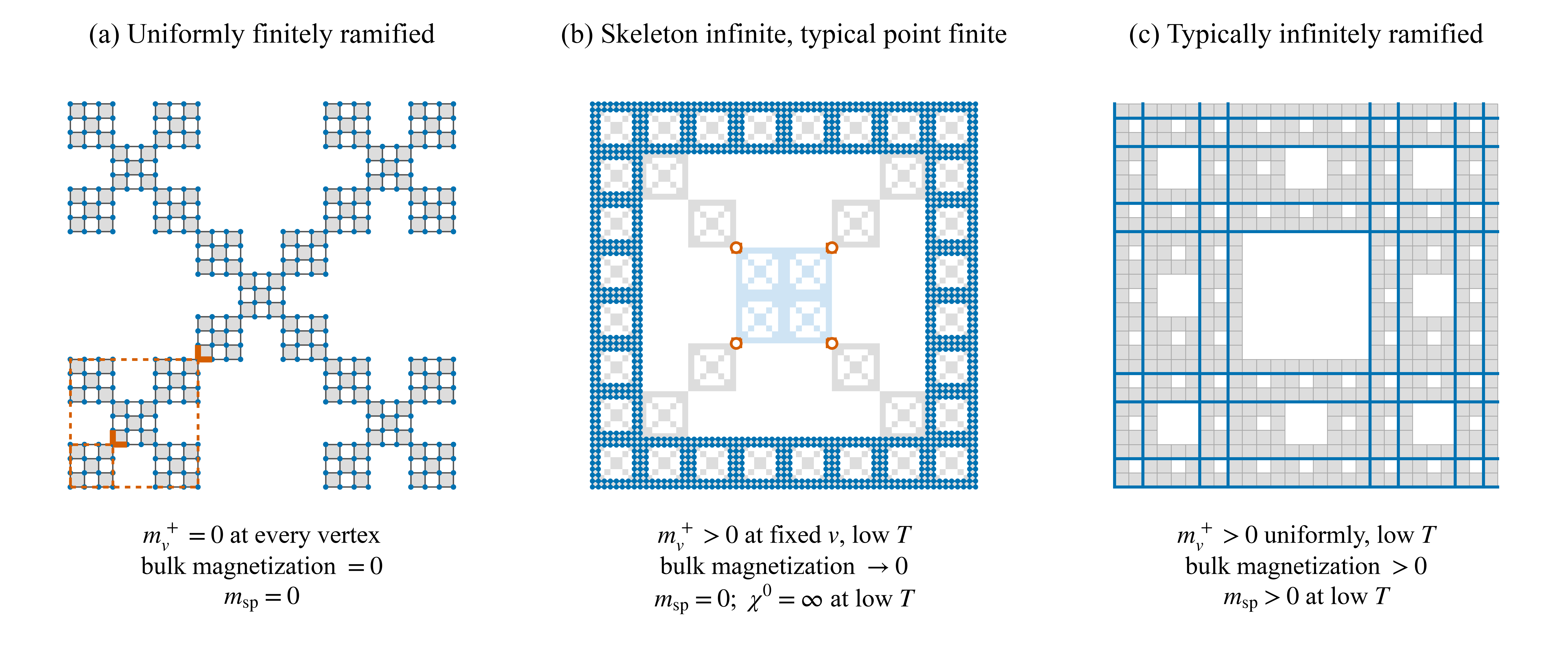}
\caption{Three geometries and three order parameters; the panel titles are the three classes of Table~\ref{tab:trichotomy}, and the text under each panel lists the proved behavior of the fixed-site magnetization $m_v^+$, the bulk magnetization, the spontaneous magnetization $m_{\rm sp}$, and, where proved, the zero-field susceptibility $\chi^0$. (a) The ``X'' pattern at level $3$. Every macro-copy attaches to the rest of the graph through its four corner vertices, and the nested approximants $V_j$ (dashed boxes) supply pairwise edge-disjoint cutsets of two bonds (orange). (b) The frame-plus-diagonals pattern of Fig.~\ref{fig:patterns}(c) at level $2$. The frame skeleton $H_2$ (blue) is infinitely ramified, while the shaded center block is attached to the rest of the graph only at the four ports (open circles); removing the $8$ bonds incident to the ports cuts it off, within the bound $K=4|P|=16$. (c) The classical carpet at level $3$. The blue rows and columns, at base-$3$ heights with digits in $\{0,2\}$, are the distributed transport channels behind the uniform isoperimetric inequality.}
\label{fig:trichotomy}
\end{figure*}

In this paper, we show that on a concrete class of planar self-similar graphs the criterion must be split into a pointwise and a bulk statement, and that between them there is a third, intermediate behavior. The graphs are generated by a finite square pattern with a complete outer frame, and spins occupy the integer corners of retained squares. Three regimes occur (Fig.~\ref{fig:trichotomy}). If every vertex is separated from infinity by infinitely many bounded cutsets, no ordering exists at any temperature. If the frame skeleton is infinitely ramified but a typical vertex is not, every fixed site orders at low temperature while the magnetization per spin vanishes at every positive temperature and the zero-field susceptibility diverges below a finite threshold. If the side-adjacency graph of the pattern is connected, so that ramification is typical in a uniform quantitative sense, the system orders in the bulk. The boundary between the last two regimes is a finite pattern check. Physically, the distinction is the energy needed to flip a large region: in the intermediate class, arbitrarily large regions are attached to the rest of the graph only through a bounded number of bonds at corner contacts.

%Section~\ref{sec:model} defines the graphs and observables. Section~\ref{sec:results} states the classification theorem, the quantitative theorem for the side-disconnected class, and the local-order and finitely ramified propositions. Section~\ref{sec:mechanism} explains the two competing geometric mechanisms; Section~\ref{sec:ising} connects them to the Ising model through random-cluster comparison and cutset counting~\cite{EST2025}; Section~\ref{sec:thermo} treats the pressure, the field limits, and the susceptibility. Section~\ref{sec:discussion} summarizes the trichotomy, explains why the bulk disorder is invisible at accessible system sizes, and lists open problems. Proofs deferred from the main text are in Appendices~\ref{app:isoperimetry}--\ref{app:sharp}.

\section{Model and observables}
\label{sec:model}
\subsection{A finite pattern and its approximants}
Fix an integer $L\ge3$ and a set of retained digits
\begin{equation}
 D\subset\{0,\ldots,L-1\}^2,\qquad m=|D|.
\end{equation}
Throughout the main classification, $D$ contains the complete outer frame
\begin{equation}
 D_{\fr}=\{(i,j):i\in\{0,L-1\}\ \text{or}\ j\in\{0,L-1\}\}.
\end{equation}
The closed squares $d+[0,1]^2$, $d\in D$, are assumed to have a connected contact graph, allowing either side or corner contact. Define
\begin{equation}
 V_0=\{0,1\}^2,\qquad
 V_{n+1}=\bigcup_{d\in D}(L^n d+V_n).
 \label{eq:construction}
\end{equation}
Let $G_n$ be the graph induced on $V_n$ by integer nearest-neighbor edges. The full-frame and contact assumptions ensure that $G_n$ is connected, that $G_n\subset G_{n+1}$, and that $G=\bigcup_nG_n$ is an infinite connected graph of maximum degree four. Write $N_n=|V_n|$. Each vertex of $V_n$ is a corner of between one and four retained unit cells, so counting cell corners gives
\begin{equation}
 m^n\le N_n\le4m^n.
 \label{eq:volume}
\end{equation}
In particular, the macro-copies in Eq.~\eqref{eq:construction} overlap along their perimeters. Appendix~\ref{app:cutblocks} proves the precise overlap statements used below, together with the fact that later stages never add vertices inside an earlier copy. These statements concern the induced nearest-neighbor graph; an induced edge need not be a side of a retained unit cell.

\begin{figure*}[t]
\centering
\includegraphics[width=\textwidth]{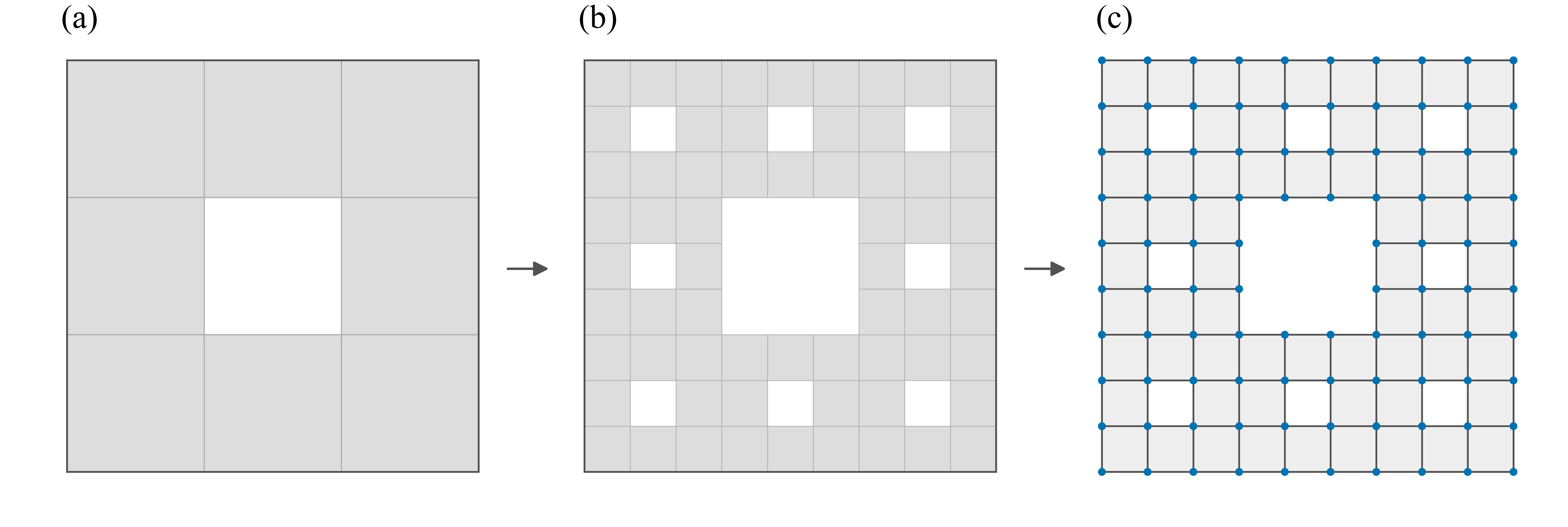}
\caption{From a finite generating pattern to an Ising graph. (a) The classical $3\times3$ pattern retains eight shaded squares and removes the center. (b) Replacing each retained square by the same pattern gives 64 retained unit squares at the second stage. (c) The corresponding graph $G_2$ has 96 spin vertices, shown as blue dots, with nearest-neighbor interactions shown as lines; the underlying retained squares are the same as in (b). The first arrow is a self-similar replacement, whereas the second places spins and bonds on the resulting geometry. Spins occupy square corners, not square centers, and coincident corners represent a single spin. White regions are removed cells.}
\label{fig:construction}
\end{figure*}

For any graph $F$, $\bd_F S$ denotes the edges of $F$ with exactly one endpoint in $S$. Thus finite boundaries count only edges present inside the specified finite graph. We write $|F|$ for its number of vertices.

The side-adjacency graph $\cA_D$ has vertex set $D$, with $d\sim e$ when $\|d-e\|_1=1$. It records a different type of connection from the actual graph $G_n$: two copies can connect through a common corner even when their digits are not adjacent in $\cA_D$. We call the pattern \emph{side-connected} if $\cA_D$ is connected and \emph{side-disconnected} otherwise.

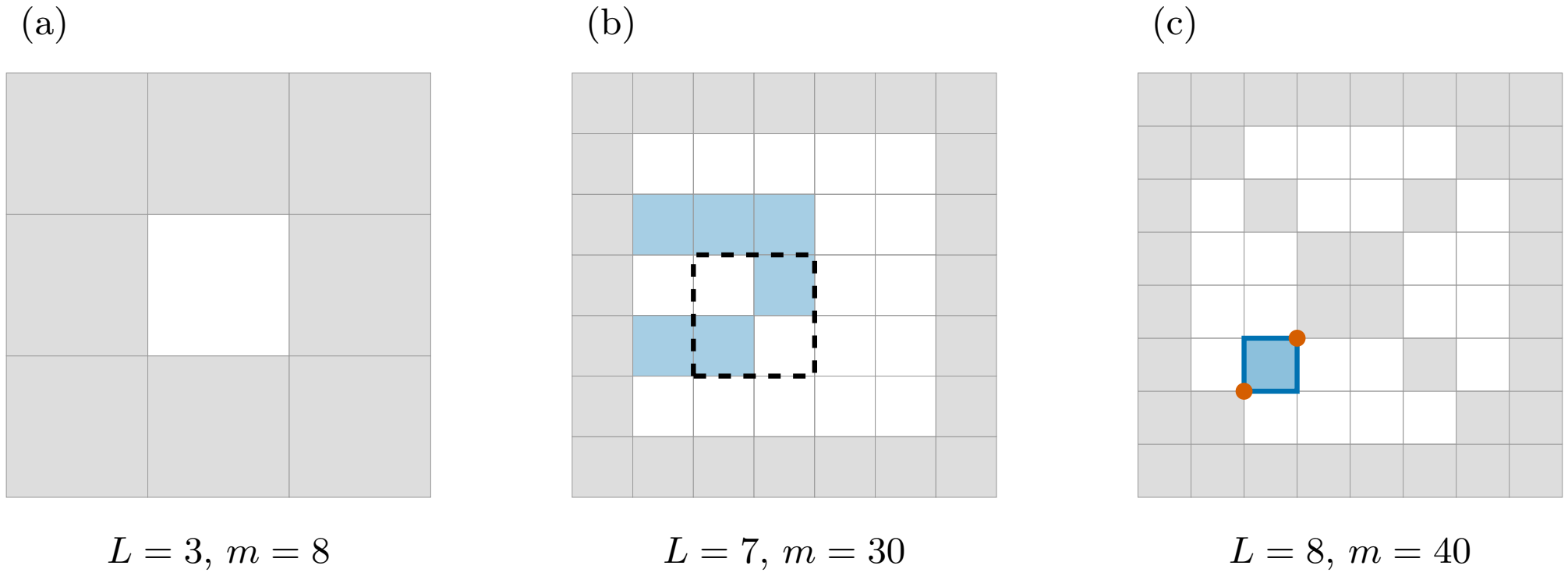
\begin{figure*}[t]
\centering
\begin{tikzpicture}[x=0.45cm,y=0.45cm]
 \begin{scope}[xscale=2.666667,yscale=2.666667]
  \foreach \x in {0,...,2} \foreach \y in {0,...,2} {
   \pgfmathtruncatemacro{\keep}{!(\x==1 && \y==1)}
   \ifnum\keep=1\fill[figgray] (\x,\y) rectangle +(1,1);\fi
   \draw[black!40,line width=0.18pt] (\x,\y) rectangle +(1,1);
  }
 \end{scope}
 \node[anchor=south west] at (0,8.3) {(a)};
 \node[anchor=north] at (4,-0.5) {$L=3$, $m=8$};
 \begin{scope}[xshift=4.8cm,xscale=1.142857,yscale=1.142857]
  \foreach \x in {0,...,6} \foreach \y in {0,...,6} {
   \pgfmathtruncatemacro{\keep}{(\x==0)||(\x==6)||(\y==0)||(\y==6)}
   \ifnum\keep=1\fill[figgray] (\x,\y) rectangle +(1,1);\fi
   \draw[black!40,line width=0.18pt] (\x,\y) rectangle +(1,1);
  }
  \foreach \x/\y in {1/2,2/2,1/4,2/4,3/4,3/3}
   {\fill[figblue!35] (\x,\y) rectangle +(1,1);\draw[black!40,line width=0.2pt] (\x,\y) rectangle +(1,1);}
  \draw[very thick,dashed] (2,2) rectangle (4,4);
 \end{scope}
 \node[anchor=south west] at (10.6667,8.3) {(b)};
 \node[anchor=north] at (14.6667,-0.5) {$L=7$, $m=30$};
 \begin{scope}[xshift=9.6cm]
  \foreach \x in {0,...,7} \foreach \y in {0,...,7} {
   \pgfmathtruncatemacro{\keep}{(\x==0)||(\x==7)||(\y==0)||(\y==7)||(\x==\y)||(\x+\y==7)}
   \ifnum\keep=1\fill[figgray] (\x,\y) rectangle +(1,1);\fi
   \draw[black!40,line width=0.18pt] (\x,\y) rectangle +(1,1);
  }
  \fill[figblue!45] (2,2) rectangle (3,3);
  \draw[figblue,very thick] (2,2) rectangle (3,3);
  \fill[figorange] (2,2) circle (0.16);\fill[figorange] (3,3) circle (0.16);
 \end{scope}
 \node[anchor=south west] at (21.3333,8.3) {(c)};
 \node[anchor=north] at (25.3333,-0.5) {$L=8$, $m=40$};
\end{tikzpicture}
\caption{Three finite generating patterns used to distinguish local and bulk order. Shaded squares are retained digits; each is replaced recursively as in Fig.~\ref{fig:construction}. (a) The classical carpet. (b) A side-connected pattern with $m=30$ that violates square symmetry and non-diagonality; the non-frame digits are shown in blue, and the dashed box marks a diagonal contact within a $2\times2$ block. Both (a) and (b) support uniform and bulk order at sufficiently low temperature. (c) The frame with two diagonals has $m=40$ and is side-disconnected. The blue square at $(2,2)$ belongs to an interior side component. It connects to other digits only at the two corners marked in orange, giving the bottleneck shown in Fig.~\ref{fig:contacts}(b). Pattern (c) supports pointwise low-temperature order, while uniform and bulk order are absent at every finite temperature.}
\label{fig:patterns}
\end{figure*}

\subsection{Four order parameters}
On a finite induced graph $F=(W,E_F)$ we take free boundary conditions and Hamiltonian
\begin{equation}
 \mathcal H_F(\sigma)=-J\sum_{\{x,y\}\in E_F}\sigma_x\sigma_y-h\sum_{v\in W}\sigma_v,
 \qquad J>0;
\end{equation}
each undirected edge is counted once, and the field $h$ is present only where stated. Set $M_F=|W|^{-1}\sum_{v\in W}\sigma_v$ and denote the finite Gibbs expectation by $\langle\cdot\rangle_{F,\beta}^{\ff}$. On $G$, let $m_v^+(\beta)$ be the zero-field plus-state magnetization, obtained from finite plus boundary conditions. On the approximants we write $Z_n(\beta,h)$ for the free-boundary partition function of $G_n$ and
\begin{equation}
 \begin{gathered}
 P_n(\beta,h)=N_n^{-1}\log Z_n(\beta,h),\\
 \overline m_n(\beta,h)=\langle M_{G_n}\rangle^{\ff}_{\beta,h}
 \end{gathered}
 \label{eq:Pn}
\end{equation}
for the finite-volume pressure and the magnetization per spin in a field $h$, so that $\partial_hP_n=\beta\overline m_n$. The infinite-volume pressure is $P_D(\beta,h)=\lim_nP_n(\beta,h)$; its existence is part of Proposition~\ref{prop:pressure}.

Volume-averaged observables are evaluated along the approximants $G_n$; the extension to induced graph balls is given in Appendix~\ref{app:balls}. We use four order parameters:
\begin{enumerate}
\item pointwise order: $m_v^+(\beta)>0$ at a fixed vertex $v$;
\item uniform order: $\inf_v m_v^+(\beta)>0$;
\item bulk order along $G_n$:
\begin{equation}
 \liminf_{n\to\infty}\langle|M_{G_n}|\rangle_{G_n,\beta}^{\ff}>0;
 \label{eq:bulk}
\end{equation}
the absolute value is necessary, because the free-boundary mean magnetization vanishes by spin-flip symmetry;
\item spontaneous magnetization, the right field derivative of the infinite-volume pressure,
\begin{equation}
 m_{\rm sp}(\beta)=\beta^{-1}\partial_h^+P_D(\beta,0),
 \label{eq:msp}
\end{equation}
with the volume limit taken before the vanishing-field limit, as in Ref.~\cite{VezzaniAverage2004}.
\end{enumerate}
The response of the side-disconnected class is measured by the zero-field thermodynamic susceptibility $\chi_D^0(\beta)$, defined in Eq.~\eqref{eq:chi0} with the same order of limits.

Several inverse temperatures appear below, all of them existence bounds rather than critical temperatures: $\beta_{\fr}$, above which every fixed vertex orders (Proposition~\ref{prop:local}); $\beta_0$, above which side-connected patterns order in bulk [Eq.~\eqref{eq:positivebulk}]; $\beta_{\rm HT}=(\log2)/(2J)$, below which $\chi_D^0$ is finite; and the susceptibility threshold $\beta_\chi\in[\beta_{\rm HT},\beta_{\fr}]$ of Theorem~\ref{thm:disconnected}.

The corner-vertex convention is substantive. Cell-center graphs have only side connections, whereas corner-vertex graphs can have uniformly short paths across a contact whose detour in the center graph grows with scale. The classification below is therefore not a relabeling of results for the cell-center discretization.

\section{Main results}
\label{sec:results}
The central result of this work is that local and bulk ferromagnetic ordering are governed by distinct geometric conditions. While the frame skeleton guarantees ordering at every fixed site at sufficiently low temperatures, bulk order requires the retained squares of the generating pattern to be connected through shared sides. This distinction separates two fundamentally different ordering behaviors within the full-frame class of self-similar graphs.
%Theorem~\ref{thm:classification} is the classification; Theorem~\ref{thm:disconnected} quantifies the side-disconnected class; Propositions~\ref{prop:local} and \ref{prop:finram} cover local order and the uniformly finitely ramified graphs of Fig.~\ref{fig:trichotomy}(a). In Theorem~\ref{thm:classification}, conditions (3) and (4) refer to the approximants $G_n$ --- graph balls are treated in Appendix~\ref{app:balls} --- while conditions (1) and (2) do not.

\begin{theorem}[Finite-pattern classification]
\label{thm:classification}
Under the full-frame and contact-connectivity assumptions, the following conditions are equivalent:
\begin{enumerate}
\item $\cA_D$ is connected.
\item There are $c>0$ and $\alpha>0$ such that, for every $n$ and $S\subset V_n$,
\begin{equation}
 |\bd_{G_n}S|\ge c\min\{|S|,N_n-|S|\}^{\alpha}.
 \label{eq:relative}
\end{equation}
\item Uniform plus-state order exists at some finite inverse temperature.
\item Bulk order as in Eq.~\eqref{eq:bulk} exists at some finite inverse temperature.
\end{enumerate}
Condition 4 can be replaced by bulk order along induced graph balls about any fixed vertex. If $\cA_D$ is disconnected, every finite inverse temperature instead satisfies
\begin{align}
 \langle|M_{G_n}|\rangle^{\ff}_{G_n,\beta}&\longrightarrow0,\nonumber\\
 N_n^{-1}\sum_{v\in V_n}m_v^+(\beta)&\longrightarrow0,\qquad
 \inf_v m_v^+(\beta)=0.
 \label{eq:negative}
\end{align}
For every pattern in the full-frame class, including side-disconnected ones, there is a finite $\beta_{\fr}$ such that every fixed vertex has positive plus-state magnetization for $\beta\ge\beta_{\fr}$.
\end{theorem}
Theorem \ref{thm:classification} identifies the geometry responsible for the separation of local and bulk order. The existence of an ordered infinite skeleton is sufficient to sustain ordering at every fixed site, but it does not guarantee macroscopic ferromagnetic order. Remarkably, the existence of bulk order can be determined directly from the connectivity of a finite generating pattern.
The temperature in an existence statement may depend on the pattern. For side-connected patterns the proof gives a single low-temperature range in which the uniform magnetization and the bulk absolute magnetization along $G_n$ are both at least $1/2$; constants for graph balls can be smaller.

The absence of bulk order in the side-disconnected class raises a further question: how does macroscopic magnetization vanish with increasing system size, and what thermodynamic response remains at low temperatures?
%Theorem~\ref{thm:disconnected} is quantitative, and its constants are fixed by the pattern (Sec.~\ref{sec:mechanism}).
An interior side component $C$ occupies the fraction $\rho=|C|/m$ of the digits, and each of its copies is isolated by at most $K$ bonds. At inverse temperature $\beta$ a given scale supplies a fully isolated block with probability of order $1-u_\beta=\rho e^{-2\beta JK}$ in the percolation comparison, and $\eta_\beta$, $\zeta_\beta$, and $\xi_D$ are the resulting exponents for the volume decay, the small-field upper bound, and the small-field lower bound, respectively.

\begin{theorem}[The side-disconnected class]
\label{thm:disconnected}
Suppose the pattern is side-disconnected, and let $\rho$, $K$, $u_\beta$, $\eta_\beta$, $\zeta_\beta$, $\xi_D$, and $\beta_{\fr}$ be the pattern constants defined in Secs.~\ref{sec:mechanism}--\ref{sec:thermo}. Then the following hold.
\begin{enumerate}
\item[(a)] Power-law upper bounds on bulk magnetization: for every finite $\beta$,
\begin{equation}
 \langle|M_{G_n}|\rangle^{\ff}\le A_\beta N_n^{-\eta_\beta},\qquad
 \frac1{N_n}\sum_v m_v^+(\beta)\le D_\beta N_n^{-2\eta_\beta},
 \label{eq:powerbulk}
\end{equation}
with $A_\beta,D_\beta<\infty$ given in Sec.~\ref{sec:mechanism}; in particular Eq.~\eqref{eq:negative} holds. Proved in Appendix~\ref{app:cutblocks}.
\item[(b)] The pressure $P_D(\beta,h)=\lim_nP_n(\beta,h)$ exists and $m_{\rm sp}(\beta)=0$ at every finite $\beta$, while
\begin{equation}
 \begin{split}
 \lim_{h\downarrow0}\liminf_n\overline m_n(\beta,h)
 &=\lim_{h\downarrow0}\limsup_n\overline m_n(\beta,h)\\
 &=m_{\rm sp}(\beta).
 \end{split}
 \label{eq:fieldlimits}
\end{equation}
Proved in Sec.~\ref{sec:thermo} and Appendix~\ref{app:thermo}.
\item[(c)] For $\beta\ge\beta_{\fr}$ and $0<\beta h\le f^{-1}$, with $f=4L-4$,
\begin{equation}
 \liminf_n\overline m_n(\beta,h)\ge c_D^{\rm resp}(\beta h)^{\xi_D},
 \label{eq:fieldlower}
\end{equation}
and the right zero-field linear-response slope is infinite, Eq.~\eqref{eq:responseinfinite}. Proved in Sec.~\ref{sec:thermo}.
\item[(d)] $P_D(\beta,h)$ is real analytic for $h\ne0$; the field derivatives $m_D=\beta^{-1}\partial_hP_D$ and $\chi_D=\partial_hm_D$ are limits of their finite-volume counterparts (Corollary~\ref{cor:susceptibility}), and for $\beta\ge\beta_{\fr}$
\begin{equation}
 \lim_{h\downarrow0}m_D(\beta,h)=0,\qquad
 \lim_{h\downarrow0}\chi_D(\beta,h)=+\infty,
 \label{eq:chidivergence}
\end{equation}
with the two-sided power bounds of Eq.~\eqref{eq:chipower}. Proved in Appendix~\ref{app:thermo}.
\item[(e)] The zero-field susceptibility $\chi_D^0$ has a finite temperature threshold:
\begin{equation}
 \begin{gathered}
 \beta_\chi:=\inf\{\beta>0:\chi_D^0(\beta)=\infty\},\\
 \beta_{\rm HT}\le\beta_\chi\le\beta_{\fr}<\infty.
 \end{gathered}
 \label{eq:chithreshold}
\end{equation}
Proved in Appendix~\ref{app:thermo}.
\end{enumerate}
\end{theorem}
%In words, the magnetization per spin of a side-disconnected carpet vanishes as a power of the volume and its spontaneous magnetization is zero at every positive temperature, yet the response to a small field is anomalously large: the magnetization grows as $(\beta h)^{\xi_D}$ with $\xi_D<1$, and the zero-field susceptibility is infinite at low temperature.
These results reveal an unconventional thermodynamic response in the absence of bulk ferromagnetic order. Although the bulk magnetization vanishes with an explicit power-law upper bound and spontaneous magnetization is absent at every positive temperature, the system remains highly responsive to an external field at sufficiently low temperatures. In particular, the small-field magnetization admits a sublinear power-law lower bound, leading to divergent zero-field susceptibility.
\begin{proposition}[Local order for every pattern]
\label{prop:local}
For every pattern in the full-frame class there is a finite $\beta_{\fr}$ such that
\begin{equation}
 m_v^+(\beta)\ge\tfrac12[\tanh(\beta J)]^{d_G(v,H)}>0
 \label{eq:localbound}
\end{equation}
for $\beta\ge\beta_{\fr}$, where $H$ is the infinite frame-skeleton subgraph defined in Sec.~\ref{sec:local}. Conversely, if $p_\beta=1-e^{-2\beta J}<1/3$, then $m_v^+(\beta)=0$ for every $v$ and $\langle|M_F|\rangle^{\ff}_{F,\beta}\le\sqrt{B(p_\beta)/|F|}$ on every finite induced graph $F$, with $B(p)=1+4p/(1-3p)$. Proved in Sec.~\ref{sec:local}.
\end{proposition}
Thus, the ordered frame skeleton sustains a nonzero magnetization at every fixed vertex, with an explicit lower bound determined by its graph distance to the skeleton.

\begin{proposition}[Uniformly finitely ramified graphs]
\label{prop:finram}
Let $G$ be an infinite, connected, locally finite graph and $k<\infty$. Suppose every vertex $v$ is separated from infinity by infinitely many pairwise edge-disjoint edge sets of size at most $k$ (every infinite self-avoiding path from $v$ uses an edge of each set). Then $\theta_v^G(p)=0$ for every $p<1$ and every $v$, hence $m_v^+(\beta)=0$ for all $v$ and all $\beta<\infty$, the plus and minus states coincide, and the zero-field Gibbs state is unique at every positive temperature.
\end{proposition}
Proved in Sec.~\ref{sec:ising}. The ``X'' pattern $L=3$, $D=\{(0,0),(1,1),(2,2),(0,2),(2,0)\}$, satisfies the hypothesis: every level-$j$ copy attaches to the rest of the graph through at most its four corner vertices, hence through at most $8$ edges, and the approximants $V_j$ themselves give pairwise edge-disjoint cutsets of size $2$, each inside the next box. This pattern has no complete outer frame, so it lies outside the class of Theorem~\ref{thm:classification}; it supplies the first row of the trichotomy of Fig.~\ref{fig:trichotomy}.

\section{Mechanism: distributed channels versus corner ports}
\label{sec:mechanism}
The physical content of the classification is the cost of isolating a large region. Flipping a connected region as a whole changes the energy by $2J$ for every bond joining it to the rest of the graph. If regions of unbounded size, covering a positive fraction of the volume, are attached by a bounded number of bonds, they can be flipped at bounded energy cost, and their orientation is not locked to the rest of the system; the bulk magnetization then averages out. If instead the number of bonds needed to isolate a region grows with its size, a Peierls-type argument keeps the bulk ordered. The two mechanisms below make these alternatives quantitative.

\begin{figure*}[t]
\centering
\includegraphics[width=0.94\textwidth]{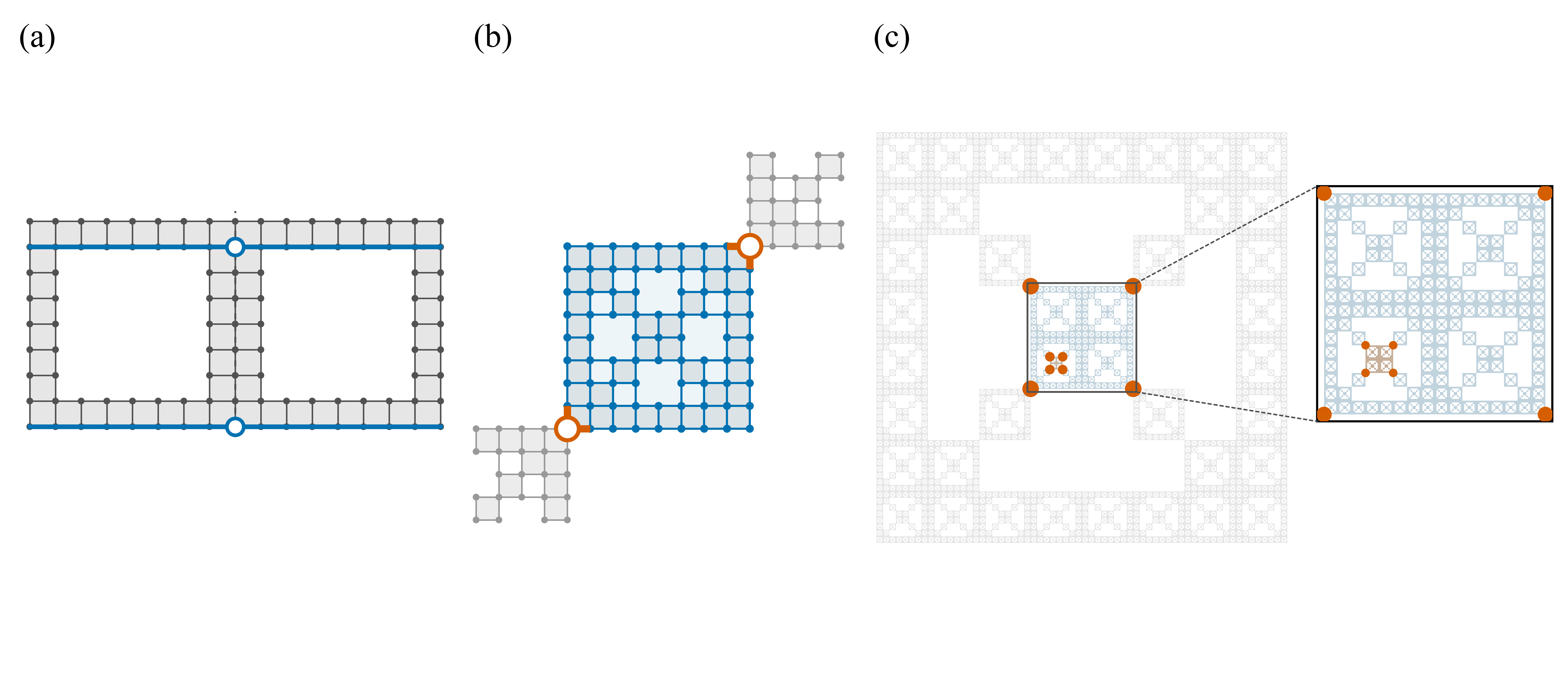}
\caption{Connections across scales in the actual corner-vertex spin graph. (a) Two pure-frame copies of side length $s=8$ meet along a full side. The blue horizontal paths illustrate distributed channels; their number can grow as $2^a$ for copies of side length $8^a$. Dots are spin vertices and lines are interaction bonds. (b) A detail of the second approximant of Fig.~\ref{fig:patterns}(c), with the child at digit $(2,2)$ highlighted. Its two common-corner ports are orange open circles. Removing the four orange bonds incident from the highlighted child disconnects the child after its ports are excluded. The port and cut-bond counts stay bounded as the child is enlarged, while its volume grows. (c) The third approximant of Fig.~\ref{fig:patterns}(c), cells only: the children of the center $2\times2$ side component at scale $64$ (light blue) and, inside one of them, its own center-component children at scale $8$ (light orange), with port vertices shown as orange dots; the inset enlarges the marked region. Nested bounded cutsets occur at a positive density of scales: the count along a random address is $\operatorname{Binomial}(k,\rho)$.}
\label{fig:contacts}
\end{figure*}

When the pattern is side-connected, adjacent child copies share full sides, and the complete rows and columns of the pattern produce families of disjoint paths whose number grows with the scale: for side-connected patterns with $q$ complete rows and columns there are $q^n$ parallel channels at level $n$ [Fig.~\ref{fig:contacts}(a)]. Routing the vertices of an arbitrary subset to boundary ports through these channels, recursively inside macro-copies (a flow argument), yields the uniform relative isoperimetric inequality~\eqref{eq:relative} with the explicit exponent $\alpha_q=\log q/\log m$ (Proposition~\ref{prop:geometry}, proved in Appendix~\ref{app:isoperimetry}). Line families and congestion estimates have been used for graph separation~\cite{GladkovaShum2018}; here they are combined with recursive transport of all cell-corner mass, and the complete rows and columns need not lie on the exterior frame --- the point of difference from the symmetry assumptions of Ref.~\cite{GibsonPivarski2010}.

When $\cA_D$ is disconnected, the frame lies in one side-connected component, so another nonempty component $C$ lies strictly inside the digit square. Put $\rho=|C|/m>0$. Let $P$ be the finite set of corners where cells in $C$ contact cells in $D\setminus C$, and set $K=4|P|$. Contact connectivity implies $P\ne\varnothing$. In a retained parent copy whose children have side length $s=L^a$, $a\ge1$, define, with the appropriate translation,
\begin{equation}
 S=\left(\bigcup_{d\in C}(sd+V_a)\right)\setminus sP.
 \label{eq:cutblock}
\end{equation}
Every edge leaving $S$ in the entire infinite graph meets a removed port, so
\begin{equation}
 |\bd_G S|\le K;
 \label{eq:boundedcut}
\end{equation}
the geometry is verified in Appendix~\ref{app:cutblocks}. These connected cut blocks have unbounded volume and uniformly bounded boundary, and they occur at a positive density of scales: along a uniform cell-corner address, the digits in a suitable window select cut blocks independently, so their number is $\operatorname{Binomial}(k,\rho)$ with $k=\lfloor n/3\rfloor$ [Fig.~\ref{fig:contacts}(c)]. Successive selected blocks are nested and their cutsets edge-disjoint. The resulting connection bounds, proved in Appendix~\ref{app:cutblocks}, are
\begin{equation}
 \frac1{N_n^2}\sum_{x,y\in V_n}\PP_p^G(x\leftrightarrow y)
 \le16\mathcal B_n(p)\longrightarrow0,
 \label{eq:pairdecay}
\end{equation}
\begin{equation}
 \frac1{N_n}\sum_{v\in V_n}\theta_v^G(p)
 \le4\left([1-\rho(1-p)^K]^k+\frac{k}{m^{n-2k}}\right),
 \label{eq:plusdecay}
\end{equation}
where
\begin{equation}
 \mathcal B_n(p)=[1-\rho(1-p)^K]^k+m^{-k}+\frac{k}{m^{n-2k}}.\label{eq:Bdef}
\end{equation}
For each fixed finite inverse temperature, put
\begin{equation}
 \begin{gathered}
 u_\beta=1-\rho e^{-2\beta JK},\qquad \delta_\beta=-\log u_\beta,\\
 \eta_\beta=\frac{\delta_\beta}{6\log m}>0.
 \end{gathered}
 \label{eq:udef}
\end{equation}
Random-cluster comparison then gives part~(a) of Theorem~\ref{thm:disconnected} with
$A_\beta=4\sqrt2\,u_\beta^{-1/2}4^{\eta_\beta}$ and $D_\beta=8u_\beta^{-1}4^{2\eta_\beta}$.

\section{From geometry to the Ising model}
\label{sec:ising}
The geometric statements of Sec.~\ref{sec:mechanism} become statements about spins through the random-cluster (Fortuin--Kasteleyn) representation, in which spin correlations are connection probabilities. Ordering questions thereby become percolation questions, and Bernoulli percolation at two parameters brackets the Ising model.

For a finite graph $F$, let $\phi_{F,p,2}^{\ff}$ be the free random-cluster measure with cluster weight two. The Edwards--Sokal representation and single-edge conditional probabilities give~\cite{Grimmett2006}
\begin{equation}
 \begin{gathered}
 \PP_{t}^{F}\preceq\phi_{F,p,2}^{\ff}\preceq\PP_p^{F},\\
 p=1-e^{-2\beta J},\qquad t=\frac p{2-p}=\tanh(\beta J),
 \end{gathered}
 \label{eq:comparison}
\end{equation}
and $\langle\sigma_x\sigma_y\rangle^{\ff}_{F,\beta}=\phi_{F,p,2}^{\ff}(x\leftrightarrow y)$. For the infinite plus state the corresponding comparison is
\begin{equation}
 \theta_v^G(t)\le m_v^+(\beta)\le\theta_v^G(p).
 \label{eq:pluscomparison}
\end{equation}
Here $\theta_v^G(s)=\PP_s^G(v\leftrightarrow\infty)$. These comparisons at two different Bernoulli parameters bound critical temperatures but do not identify them.

The role of the finite-volume observable can be stated directly. Conditional on random-cluster sizes $c_1,\ldots,c_r$, the total spin is $\sum_i\varepsilon_i c_i$ with independent symmetric signs. If $L_F=\max_i c_i$, averaging the sign of a largest cluster gives
\begin{equation}
 \frac{L_F}{|F|}\le\EE(|M_F|\mid c_1,\ldots,c_r)
 \le\sqrt{\frac{L_F}{|F|}}.
\end{equation}
Consequently, if $g_F(s)=\EE_s^F[L_F/|F|]$ denotes the Bernoulli largest-cluster fraction,
\begin{equation}
 g_F(t)\le\langle|M_F|\rangle^{\ff}_{F,\beta}\le\sqrt{g_F(p)}.
 \label{eq:giant}
\end{equation}
Bulk order along a prescribed sequence is thus a giant-cluster existence question.

\begin{lemma}
\label{lem:finitecuts}
For finite connected graphs satisfying Eq.~\eqref{eq:relative} with fixed $c>0$ and $0<\alpha<1$, there exists $\Lambda_*=\Lambda_*(c,\alpha)<\infty$ such that the number of inclusion-minimal $u$--$v$ edge cutsets of size $b$ is at most $\Lambda_*^b$, uniformly in the graph and the distinct terminals $u,v$.
\end{lemma}
Appendix~\ref{app:contraction} gives a finite-volume adaptation of the minimum-mass contraction scheme of Ref.~\cite{EST2025}, Sec.~2.

If $u,v$ are disconnected in Bernoulli percolation, the closed edges contain such a minimal cutset. For $p_0=1-1/(3\Lambda_*)<1$, the union bound yields
\begin{equation}
 \PP_p^F(u\not\leftrightarrow v)
 \le\frac{\Lambda_*(1-p)}{1-\Lambda_*(1-p)}\le\frac12
 \quad(p\ge p_0).
 \label{eq:pair}
\end{equation}
Choose $\beta_0<\infty$ with $\tanh(\beta_0J)\ge p_0$. Averaging Eq.~\eqref{eq:pair} over pairs and applying Eq.~\eqref{eq:comparison} gives
\begin{equation}
 \langle|M_{G_n}|\rangle^{\ff}\ge
 \langle M_{G_n}^2\rangle^{\ff}\ge\frac12
 \quad(\beta\ge\beta_0).
 \label{eq:positivebulk}
\end{equation}
For a fixed vertex $v$ and radius $R$, choose a sufficiently large approximant containing $v$ and some vertex outside $B_G(v,R)$. Equation~\eqref{eq:pair} gives probability at least $1/2$ to connect outside that ball in $G$. Letting $R\to\infty$ and using local finiteness proves $\inf_v\theta_v^G(p_0)\ge1/2$, and hence uniform plus-state order. With Proposition~\ref{prop:geometry} this establishes the positive implications in Theorem~\ref{thm:classification}; the negative direction follows from Eq.~\eqref{eq:pairdecay} and the upper random-cluster comparison, applied at $p=1-e^{-2\beta J}$ with the addition of all infinite-graph edges in Eq.~\eqref{eq:pairdecay}, giving
\begin{equation}
 \langle|M_{G_n}|\rangle^{\ff}\le4\sqrt{\mathcal B_n(1-e^{-2\beta J})}\longrightarrow0.
 \label{eq:Mdecay}
\end{equation}
Together with Appendices~\ref{app:cutblocks} and \ref{app:balls}, this proves the equivalences and the negative statements of Theorem~\ref{thm:classification}.

\begin{proof}[Proof of Proposition~\ref{prop:finram}]
For a vertex $v$, take $r$ pairwise edge-disjoint cutsets of size at most $k$ separating it from infinity. Under $\PP_p^G$ each is entirely closed with probability at least $(1-p)^k$, independently. An infinite self-avoiding path from $v$ crosses every one of them, so
\begin{equation}
 \theta_v^G(p)\le\bigl[1-(1-p)^k\bigr]^r.
\end{equation}
Letting $r\to\infty$ gives $\theta_v^G(p)=0$ for $p<1$, and Eq.~\eqref{eq:pluscomparison} gives $m_v^+(\beta)=0$ for all $\beta<\infty$. The minus state satisfies the same bound, so the two extremal states have equal one-point marginals; every Gibbs measure is sandwiched stochastically between them by FKG monotonicity, hence the zero-field Gibbs state is unique~\cite{FriedliVelenik2017}, Chap.~3.
\end{proof}

\subsection{Local order sustained by the frame skeleton}
\label{sec:local}
Let $H_n,H$ be the approximants and infinite graph generated by the pure frame $D_{\fr}$. Its side graph is connected, so the positive argument above applies to $H_n$. Let $t_{\fr}<1$ be the uniform parameter supplied by Eq.~\eqref{eq:pair} for the family $H_n$. Thus $\PP_t^{H_n}(x\leftrightarrow y)\ge1/2$ for every $n$, $x,y\in H_n$, and $t\ge t_{\fr}$; the same argument gives $\inf_{h\in H}\theta_h^H(t)\ge1/2$.

For $v\in G$, take a shortest path to $H$, of length $\ell=d_G(v,H)$. Positive association of the path-open event and the event that its endpoint percolates inside $H$ gives $\theta_v^G(t)\ge t^\ell/2$. Equation~\eqref{eq:pluscomparison} then gives Eq.~\eqref{eq:localbound} whenever $\tanh(\beta J)\ge t_{\fr}$, with $\beta_{\fr}$ defined by equality. This completes the proof of Theorem~\ref{thm:classification}.

If $m>4L-4$, the frame graph has zero density in the natural approximants:
\begin{equation}
 \frac{|V(H)\cap V_n|}{N_n}\le4\left(\frac{4L-4}{m}\right)^n\longrightarrow0.
\end{equation}
The equality $V(H)\cap[0,L^n]^2=V(H_n)$ follows from complete frames and the absence of subsequent filling. For a uniform vertex $U_n$ of $V_n$, Eq.~\eqref{eq:powerbulk} gives, for every $\varepsilon>0$,
\begin{equation}
 \PP\{m_{U_n}^+(\beta)\ge\varepsilon\}
 \le\varepsilon^{-1}D_\beta N_n^{-2\eta_\beta}\longrightarrow0.
\end{equation}
In the side-disconnected case, at sufficiently low temperature every fixed vertex has positive magnetization, while the magnetization seen at a uniformly sampled vertex tends to zero in probability. This expresses the distinction between a fixed-location limit and a volume-typical limit.

At high temperature all patterns are disordered. A direct, deliberately nonsharp bound follows from degree four: if $p=1-e^{-2\beta J}<1/3$, counting self-avoiding open paths gives
\begin{equation}
 \EE_p|\cC(v)|\le1+\frac{4p}{1-3p}=:B(p).
\end{equation}
Therefore $m_v^+(\beta)=0$ and $\langle|M_F|\rangle_{F,\beta}^{\ff}\le\sqrt{B(p)/|F|}$ for every finite induced graph $F$, giving the uniform high-temperature interval $\beta<\log(3/2)/(2J)$.

\section{Thermodynamic limit and field response}
\label{sec:thermo}
\begin{figure*}[t]
\centering
\includegraphics[width=\textwidth]{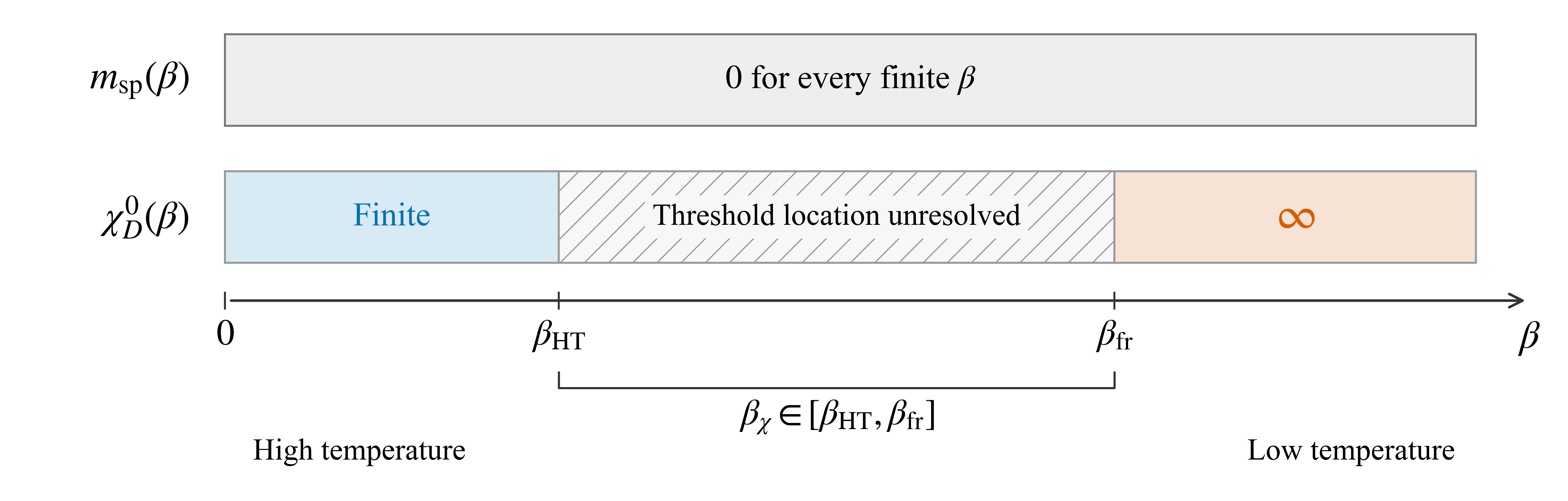}
\caption{Temperature regimes proved for the side-disconnected class. The thermodynamic spontaneous magnetization is zero for every finite inverse temperature. The zero-field susceptibility $\chi_D^0$, defined with the volume limit taken first, is finite for $\beta<\beta_{\rm HT}=(\log2)/(2J)$ and infinite for $\beta\ge\beta_{\fr}$. Its monotonicity implies a single threshold $\beta_\chi\in[\beta_{\rm HT},\beta_{\fr}]$. The hatched interval marks the range in which its location remains undetermined; the behavior at $\beta_\chi$ is also unresolved. The horizontal axis is schematic.}
\label{fig:response-regimes}
\end{figure*}

\begin{table*}[t]
\caption{The trichotomy. $m_v^+$: fixed-site plus-state magnetization; bulk: the volume-averaged observables $\langle|M_{G_n}|\rangle^{\ff}$ and $N_n^{-1}\sum_vm_v^+$; $m_{\rm sp}$: pressure-derived spontaneous magnetization; $\chi^0$: zero-field susceptibility.}
\label{tab:trichotomy}
\begin{ruledtabular}
\begin{tabular}{lllll}
Geometry & Example & $m_v^+$ & bulk, $m_{\rm sp}$ & $\chi^0$\\
\hline
Uniformly finitely ramified & X pattern & $0$ & $0$ & ---\\
Skeleton infinite, typical point finite & Fig.~\ref{fig:patterns}(c) & $>0$ at low $T$ & $0$ & diverges at low $T$\\
Typically infinitely ramified & Figs.~\ref{fig:patterns}(a,b) & uniform $>0$ & $>0$ & ordered phase\\
\end{tabular}
\end{ruledtabular}
\end{table*}

%This section concerns the finite-volume pressure $P_n$ and magnetization $\overline m_n$ of Eq.~\eqref{eq:Pn} and their limits. The general relation between spontaneous magnetization and average percolation is due to Vezzani~\cite{VezzaniAverage2004}; the estimates needed for the present graph sequence are collected in Proposition~\ref{prop:pressure}, whose quantitative proof is in Appendix~\ref{app:thermo}.
Although the absence of bulk order has been established for side-disconnected patterns, a further question remains: how does such a system respond to an external magnetic field? In particular, the presence of strongly correlated frame subgraphs suggests that the disappearance of spontaneous magnetization need not imply a finite susceptibility. To investigate this possibility, we first establish the thermodynamic limits of the pressure and magnetization. The general relation between spontaneous magnetization and average percolation is due to Vezzani~\cite{VezzaniAverage2004}. The estimates needed for the present graph sequence are collected in Proposition 3, whose quantitative proof is given in Appendix D.
\begin{proposition}[Thermodynamic order]
\label{prop:pressure}
For every pattern in Theorem~\ref{thm:classification}, the pressure $P_D(\beta,h)=\lim_n P_n(\beta,h)$ exists, locally uniformly in $\beta\ge0$ and $h\in\mathbb R$. The condition $m_{\rm sp}(\beta)>0$ for some finite $\beta$ is equivalent to $D$ being side-connected. In the side-disconnected case $m_{\rm sp}(\beta)=0$ for every finite $\beta$, whereas in the side-connected case $m_{\rm sp}(\beta)\ge1/2$ throughout the low-temperature interval in Eq.~\eqref{eq:positivebulk}. In both cases Eq.~\eqref{eq:fieldlimits} holds.
\end{proposition}

The pressure exists because $G_n$ is assembled from $m$ copies of $G_{n-1}$ sharing only perimeter vertices: removing $b$ vertices changes $\log Z$ by at most $b(\log2+\beta(4J+|h|))$, so the gluing errors, divided by $m^n$, form a summable geometric series with ratio $L/m$. The same estimate gives an explicit convergence rate and the boundary independence of the pressure (Appendix~\ref{app:thermo}). The field limits~\eqref{eq:fieldlimits} follow from convexity: $P_D$ is even and convex in $h$, and secant bounds for the convex functions $P_n$ squeeze the volume limits of $\overline m_n$ between the one-sided derivatives of $P_D$.

\subsection{Suppression of magnetization by connectivity bottlenecks}
The multiscale connectivity bottlenecks identified in Sec. IV not only suppress zero-field bulk order but also constrain the growth of magnetization in a weak external field. This can be quantified by controlling the size distribution of percolation clusters. In the side-disconnected case, fix $k\ge1$ and $n\ge2k$. In a uniform address inspect positions $n-2k+1,\ldots,n-k$, rather than positions tied to $\lfloor n/3\rfloor$. Every selected cut block is contained in the same level-$2k$ parent copy, of at most $4m^{2k}$ vertices. On the complement of the deleted-port exceptions, a single entirely closed selected cutset confines the full infinite-graph cluster to such a block. The exceptions have probability at most $km^{-k}$, and the number of selections is again $\operatorname{Binomial}(k,\rho)$. Therefore
\begin{equation}
 \begin{split}
 \frac1{N_n}\sum_{v\in V_n}\PP_p^G\{|\cC(v)|>4m^{2k}\}
 \le4[u(p)^k+km^{-k}],\\
 u(p)=1-\rho(1-p)^K,
 \qquad n\ge2k.
 \end{split}
 \label{eq:fixedtail}
\end{equation}
Infinite clusters are included in the event on the left.

Add a fixed positive ghost spin to the random-cluster representation, with an edge to each vertex. Its edge parameter is $1-e^{-2\beta h}$; the original edge parameter is $p_\beta=1-e^{-2\beta J}$. The random-cluster measure is dominated by independent percolation at these two parameters, and the spin magnetization is the probability of connection to the ghost~\cite{Grimmett2006}. Conditional on an original Bernoulli cluster of size $w$, that connection has probability $1-e^{-2\beta hw}$. Truncating at $w=4m^{2k}$ and using Eq.~\eqref{eq:fixedtail} gives
\begin{equation}
 \overline m_n(\beta,h)\le8\beta h m^{2k}+8u_\beta^k,
 \quad n\ge2k,
 \label{eq:fieldbound}
\end{equation}
because $mu_\beta\ge8$ implies $km^{-k}\le u_\beta^k$. For fixed $k$, take the volume upper limit, then $h\downarrow0$, and finally $k\to\infty$. Equations~\eqref{eq:fieldlimits} and \eqref{eq:fieldbound} prove $m_{\rm sp}(\beta)=0$ at every finite temperature in this class, part~(b) of Theorem~\ref{thm:disconnected}. The even pressure is differentiable at zero, with derivative zero.

For a quantitative version, choose
\begin{equation}
 k=\left\lfloor\frac{\log[1/(\beta h)]}{2\log m+\delta_\beta}\right\rfloor\ge1.
\end{equation}
Then, for sufficiently small $h>0$,
\begin{equation}
 \begin{split}
 \limsup_n\overline m_n(\beta,h)
 &\le8(1+u_\beta^{-1})(\beta h)^{\zeta_\beta},\\
 \zeta_\beta&=\frac{\delta_\beta}{2\log m+\delta_\beta}>0.
 \end{split}
 \label{eq:fieldpower}
\end{equation}

\subsection{Enhanced field response of the frame subgraphs}
The frame subgraphs give a complementary lower bound. Write $f=4L-4$ and $F_k=|V(H_k)|$, so $f^k\le F_k\le4f^k$. Applying Eqs.~\eqref{eq:pair} and \eqref{eq:comparison} directly in each $H_k$ gives all its zero-field pair correlations at least $1/2$ for $\beta\ge\beta_{\fr}$.

\begin{proposition}[Low-temperature response in the disconnected class]
\label{prop:response}
Suppose the pattern is side-disconnected. Set
\begin{equation}
 \xi_D=\frac{\log(m/f)}{\log f},\qquad
 c_D^{\rm resp}=\frac{f}{32m\cosh 1}.
\end{equation}
Then $0<\xi_D<1$. For $\beta\ge\beta_{\fr}$ and $0<\beta h\le f^{-1}$, Eq.~\eqref{eq:fieldlower} holds. Furthermore,
\begin{equation}
 P_D(\beta,h)-P_D(\beta,0)
 \ge\frac{c_D^{\rm resp}}{1+\xi_D}(\beta h)^{1+\xi_D}.
 \label{eq:pressurelower}
\end{equation}
In this regime $m_{\rm sp}(\beta)=0$, but the right zero-field linear response slope is infinite:
\begin{equation}
 \lim_{h\downarrow0}
 \frac{\partial_h^+P_D(\beta,h)-\partial_h^+P_D(\beta,0)}
      {\beta h}=+\infty.
 \label{eq:responseinfinite}
\end{equation}
The finite free-boundary susceptibilities also satisfy
\begin{equation}
 \chi_n(\beta,0):=\partial_h\overline m_n(\beta,0)
 \ge\frac{\beta}{8}\left(\frac{f^2}{m}\right)^n\longrightarrow\infty.
 \label{eq:finitechi}
\end{equation}
\end{proposition}
The proof, given in Appendix~\ref{app:thermo}, rests on frame replication. Every level-$k$ macro-copy contains a translated pure-frame graph $H_k$, whose spins are strongly correlated for $\beta\ge\beta_{\fr}$. A field with $\beta h\approx f^{-k}$ aligns each such copy as a whole, and these copies cover a fraction of order $(f/m)^k$ of the volume, which yields the power $(\beta h)^{\xi_D}$ in Eq.~\eqref{eq:fieldlower}.

\subsection{Divergent susceptibility without spontaneous magnetization}
\label{sec:susceptibility}
The preceding bounds reveal an unusual thermodynamic response: the spontaneous magnetization vanishes, yet the ratio of magnetization to the applied field diverges as the field approaches zero. We now establish that this singular response also implies a divergence of the ordinary susceptibility, with the thermodynamic limit taken before the zero-field limit. The proofs, which combine the Lee--Yang factorization, Vitali convergence, and GHS concavity, are deferred to Appendix~\ref{app:thermo}.

\begin{corollary}
\label{cor:susceptibility}
For every full-frame pattern and every fixed $\beta>0$, $P_D(\beta,h)$ is real analytic for $h\ne0$. For $h>0$ the limits
\begin{align}
 m_D(\beta,h)&:=\beta^{-1}\partial_hP_D(\beta,h)
              =\lim_n\overline m_n(\beta,h),\nonumber\\
 \chi_D(\beta,h)&:=\partial_hm_D(\beta,h)
              =\lim_n\partial_h\overline m_n(\beta,h)
 \label{eq:ordinarychi}
\end{align}
exist locally uniformly away from zero. In the side-disconnected class, for $\beta\ge\beta_{\fr}$, Eq.~\eqref{eq:chidivergence} holds, and more quantitatively, for sufficiently small $h>0$,
\begin{equation}
 C_- (\beta h)^{-a_\beta}
 \le \frac{\chi_D(\beta,h)}{\beta}
 \le C_+ (\beta h)^{-(1-\zeta_\beta)},
 \label{eq:chipower}
\end{equation}
where $a_\beta=\zeta_\beta(1-\xi_D)/\xi_D>0$ and $C_\pm>0$ depend on the fixed pattern and temperature.
\end{corollary}

\begin{corollary}
\label{cor:chithreshold}
Suppose the pattern is side-disconnected. The limit
\begin{equation}
 \chi_D^0(\beta):=\lim_{h\downarrow0}\chi_D(\beta,h)
 =\lim_{h\downarrow0}\frac{m_D(\beta,h)}{h}
 \label{eq:chi0}
\end{equation}
exists in $[0,\infty]$ and is nondecreasing in $\beta>0$. With $t_\beta=\tanh(\beta J)$,
\begin{equation}
 \chi_D^0(\beta)\le\beta\left(1+\frac{4t_\beta}{1-3t_\beta}\right)
 \quad\text{if }3t_\beta<1.
 \label{eq:chihight}
\end{equation}
Consequently the threshold $\beta_\chi$ in Eq.~\eqref{eq:chithreshold} satisfies $\beta_{\rm HT}\le\beta_\chi\le\beta_{\fr}<\infty$, with $\chi_D^0$ finite below $\beta_\chi$ and infinite above it.
\end{corollary}

Two high-temperature bounds appear because different observables are compared with different percolation parameters: the plus state is controlled through $p_\beta=1-e^{-2\beta J}$ [Eq.~\eqref{eq:pluscomparison}], giving $p_\beta<1/3$ in Proposition~\ref{prop:local}, whereas the high-temperature expansion of free-boundary correlations is controlled by $t_\beta=\tanh(\beta J)$, giving $t_\beta<1/3$, that is $\beta<\beta_{\rm HT}$, in Eq.~\eqref{eq:chihight}. The susceptibility is finite at each fixed positive field; its divergence occurs only on subsequently taking $h\downarrow0$. Equation~\eqref{eq:finitechi} concerns the other order of limits, and the two conclusions have separate proofs. Figure~\ref{fig:response-regimes} summarizes the proved ranges.

Infinite susceptibility without spontaneous magnetization is already established for Cayley trees~\cite{Matsuda1974}, and singular response on deterministic fractal modular networks has been studied~\cite{Hinczewski2007}. The mechanism there and here is the same --- large finitely-connected regions responding coherently to a small field --- but the present class is planar, has maximum degree four, uniform couplings, and a vanishing outer-boundary-to-volume ratio.

\section{Discussion}
\label{sec:discussion}
\begin{table}[t]
\caption{Proved upper bound $\langle|M_{G_n}|\rangle^{\ff}\le A_\beta N_n^{-\eta_\beta}$ for Fig.~\ref{fig:patterns}(c) ($L=8$, $m=40$), for two choices of the interior side component $C$: a singleton digit ($\rho=1/40$, $K=8$) and the center $2\times2$ block ($\rho=1/10$, $K=16$). $N_{1/2}$ is the volume at which the bound first drops below $1/2$. These are the proved upper bounds, not sharp decay rates; the finite approximants reachable numerically ($N\lesssim10^7$) are many orders of magnitude below every $N_{1/2}$ listed.}
\label{tab:decay}
\begin{ruledtabular}
\begin{tabular}{lllll}
$C$ & $\beta J$ & $\eta_\beta$ & $A_\beta$ & $N_{1/2}$\\
\hline
singleton $(2,2)$ & $0.5$ & $3.8\times10^{-7}$ & $5.7$ & $10^{2.8\times10^{6}}$\\
 & $0.7$ & $1.5\times10^{-8}$ & $5.7$ & $10^{6.8\times10^{7}}$\\
 & $1.0$ & $1.3\times10^{-10}$ & $5.7$ & $10^{8.3\times10^{9}}$\\
center block & $0.5$ & $5.1\times10^{-10}$ & $5.7$ & $10^{2.1\times10^{9}}$\\
 & $0.7$ & $8.4\times10^{-13}$ & $5.7$ & $10^{1.2\times10^{12}}$\\
 & $1.0$ & $5.5\times10^{-17}$ & $5.7$ & $10^{1.9\times10^{19}}$\\
\end{tabular}
\end{ruledtabular}
\end{table}

%The results organize into a trichotomy for the ramification criterion, summarized in Table~\ref{tab:trichotomy}. Read pointwise, ``infinitely ramified'' asks only for one infinitely ramified connected subgraph, and the complete frame skeleton already provides it in every full-frame pattern. Read in bulk, it must hold at a positive fraction of the volume, and the right quantitative form is the uniform relative isoperimetric inequality~\eqref{eq:relative}, equivalent here to the pattern being side-connected. The intermediate class is finitely ramified in the literal sense, yet carries fixed-site order.
Our results demonstrate that the geometric conditions required to sustain local magnetic order can be fundamentally different from those required for bulk spontaneous magnetization. In self-similar carpet graphs, a side-connected frame skeleton can sustain long-range correlations, while recurrent connectivity bottlenecks across scales suppress bulk order. The coexistence of these two geometric structures also leads to a singular magnetic response, characterized by vanishing spontaneous magnetization and divergent zero-field susceptibility at sufficiently low temperatures.

These findings refine the interpretation of the ramification criterion by distinguishing local and bulk notions of magnetic order, as summarized in Table~\ref{tab:trichotomy}. Within the full-frame class, the existence of an infinitely ramified subgraph is sufficient to sustain fixed-site order at low temperatures. Bulk order, however, requires a stronger geometric condition, expressed here by a uniform relative isoperimetric inequality and equivalently by the side connectivity of the generating pattern. The intermediate class therefore illustrates that bounded-cut regions and fixed-site magnetic order can coexist within the same system.

The bulk disorder of the middle class is invisible at accessible sizes. For pattern~(c), each retained scale contributes a factor $u_\beta=1-\rho e^{-2\beta JK}$ to the connection bound, and the proved volume decay is $A_\beta N_n^{-\eta_\beta}$ with $\eta_\beta=\delta_\beta/(6\log m)$. Table~\ref{tab:decay} gives the exponent and the volume $N_{1/2}$ at which the bound first falls below $1/2$, computed from Eq.~\eqref{eq:udef} and the expression for $A_\beta$ given below it. At $\beta J=0.6$ the per-scale retention factor $\rho e^{-2\beta JK}$ is of order $10^{-6}$ or smaller, and the bound constrains only astronomically large approximants. A finite-size simulation would show apparent order inherited from the frame skeleton.

The ordering classification and the local and bulk estimates persist for deterministic nonuniform couplings satisfying $0<J_-\le J_e\le J_+<\infty$, through the Bernoulli parameters $\tanh(\beta J_-)$ and $1-e^{-2\beta J_+}$; the pressure and susceptibility results are stated for uniform couplings only. Open problems include the exact location and endpoint behavior of $\beta_\chi$, sharpness of the exponents $\eta_\beta,\zeta_\beta,\xi_D$, patterns without a complete frame, the cell-center discretization, unrestricted exhaustion sequences, and the higher-dimensional sparse-hyperplane conjecture of Ref.~\cite{GibsonPivarski2010}.

%\paragraph{Scope of the results.}
%No general form of Mandelbrot's ramification conjecture is addressed: the classification applies to corner-vertex graphs generated by full-frame square patterns only. No critical temperatures are computed or equated. The isoperimetric exponents are geometric constants, not identified Ising critical exponents; the field and susceptibility exponents $\zeta_\beta$, $a_\beta$, and the volume exponent $\eta_\beta$ are proved bounds, not asserted to be sharp. The pressure results hold for the approximants $G_n$ and uniform couplings, not for arbitrary exhaustions or couplings. The qualitative absence of bulk order in the side-disconnected class is an instance of strong separability, developed in Ref.~\cite{CampariThesis2011}, Chap.~6, and Ref.~\cite{CampariCassi2011}: for each fixed $r$, the binomial left tail and the port exceptions show that pairs separated by $r$ nested finite sets of boundary at most $K$ have density one. The new content is the uniform isoperimetry for the full volume of each approximant, the finite-pattern classification, the quantitative volume and cluster-tail rates, and the pressure and susceptibility conclusions. Earlier self-similar examples already combine bounded cut blocks with ordinary percolation~\cite{Shinoda2012}.

%\paragraph{Use of AI tools.}
%AI-based tools were used to assist in drafting, checking derivations, and preparing figures. The authors take full responsibility for the content.

\section*{Data availability}
No numerical or experimental datasets were generated. The mathematical definitions, constructions, and proofs are contained in this article.

\appendix
\section{Uniform relative isoperimetry}
\label{app:isoperimetry}
\begin{proposition}
\label{prop:geometry}
Suppose $\cA_D$ is connected and $D$ contains at least $q\ge2$ complete rows and $q$ complete columns. For every finite approximant,
\begin{equation}
 |\bd_{G_n}S|\ge c_q\min\{|S|,N_n-|S|\}^{\alpha_q},
 \label{eq:qiso}
\end{equation}
where one may take
\begin{align}
 \alpha_q&=\frac{\log q}{\log m},&
 A_q&=\frac{8q}{1-2q/m},&
 c_q&=\frac1{128m(A_q+1)}.
 \label{eq:constants}
\end{align}
The complete rows and columns need not lie on the exterior frame.
\end{proposition}

\begin{proof}
Choose sets $R,C$ of $q$ complete row and column digits, and set
\begin{align}
 T_n^y&=\left\{\sum_{j=0}^{n-1}r_jL^j:r_j\in R\right\},\nonumber\\
 T_n^x&=\left\{\sum_{j=0}^{n-1}c_jL^j:c_j\in C\right\}.
\end{align}
Each set has $q^n$ elements. All horizontal paths across the square at heights in $T_n^y$, and vertical paths at coordinates in $T_n^x$, belong to $G_n$. Let $\nu_n^W,\nu_n^E$ be uniform measures on their west and east endpoints, and $\nu_n^S,\nu_n^N$ the corresponding south and north measures. At $n=0$ both digit sets are $\{0\}$.

Flows are signed on oriented edges, with divergence equal to source minus sink and load equal to absolute net edge flow. Between any two side measures there is a flow with edge load at most $q^{-n}$. For opposite sides, use the parallel lines. For adjacent sides, distribute mass uniformly over the $q^{2n}$ pairs of row and column coordinates and use an L-shaped path. The same rows and columns work for every orientation; symmetry of $D$ is not required.

For a vertex set $S$, put $t=\nu_n^W(S)$ and $b=|\bd_{G_n}S|$. Independently choose $y,z\in T_n^y$ and $x\in T_n^x$, and take the path
\begin{equation}
 (0,y)\longrightarrow(x,y)\longrightarrow(x,z)\longrightarrow(0,z).
\end{equation}
The probability that the endpoints lie on opposite sides of $S$ is $2t(1-t)$. Expected edge traversal counts are at most $2q^{-n}$ horizontally and $q^{-n}$ vertically. Thus
\begin{equation}
 t(1-t)\le bq^{-n}.
 \label{eq:portmix}
\end{equation}

Let $\mu_n$ be the distribution of a uniform digit address and a uniform cell-corner label. For every $v\in V_n$,
\begin{equation}
 \frac1{4m^n}\le\mu_n(v)\le\frac1{m^n},\qquad
 \mu_n=\frac1m\sum_{d\in D}(\tau_d)_*\mu_{n-1},
 \label{eq:marked}
\end{equation}
where $\tau_d(x)=L^{n-1}d+x$. We construct a flow from $\mu_n$ to $\nu_n^W$ with maximum load $f_n\le A_qq^{-n}$.

First put a copy of the level-$(n-1)$ flow, scaled by $1/m$, in every macro-copy. Its sink measure is the average of the child west-port measures. Fix a spanning tree of $\cA_D$. On this tree, transport supplies $1/m$ at all digits to demands $1/q$ at the $q$ digits $(0,r)$, $r\in R$. These demand digits exist because their rows are complete. Each signed tree-edge flow has magnitude at most one. Within each of the two adjacent copies, route between its west port and its port on the common side. The two measures on that shared side coincide exactly as measures on physical vertices, so their divergences cancel. The final sink is $\nu_n^W$.

A grid edge lies in at most two macro-copies, and each tree vertex has degree at most four. Consequently,
\begin{equation}
 f_n\le\frac2m f_{n-1}+8q^{-(n-1)}.
 \label{eq:flowrec}
\end{equation}
At level zero the four corner masses can be routed to $(0,0)$ with load at most one. Since $m\ge q(2L-q)\ge3q$, induction with Eq.~\eqref{eq:constants} proves $f_n\le A_qq^{-n}$.

Put $u=\mu_n(S)$. Summing the divergence over $S$ gives $|u-t|\le A_qbq^{-n}$. The function $u(1-u)$ is 1-Lipschitz on $[0,1]$; Eq.~\eqref{eq:portmix} implies
\begin{equation}
 u(1-u)\le(A_q+1)bq^{-n}.
\end{equation}
If $|S|\le N_n/2$, Eq.~\eqref{eq:marked} gives $u\ge|S|/(4m^n)$ and $1-u\ge1/8$. Hence
\begin{equation}
 |\bd_{G_n}S|\ge\frac1{32(A_q+1)}\left(\frac qm\right)^n|S|.
 \label{eq:onestage}
\end{equation}

Empty and full sets are immediate. For $1\le s=|S|\le N_n/2$, choose
\begin{equation}
 k=\min\{n,\lceil\log_m(2s)\rceil\}.
\end{equation}
If $k<n$, each level-$k$ copy has at least $m^k\ge2s$ vertices, so its intersection with $S$ has size at most half its volume. If $k=n$, the same statement follows by assumption. Apply Eq.~\eqref{eq:onestage} in all level-$k$ copies. Each vertex is covered at least once and each internal edge at most twice. Every copy-internal cut edge is a cut edge of $G_n$, so
\begin{align}
 |\bd_{G_n}S|&\ge\frac{s}{64(A_q+1)}\left(\frac qm\right)^k\nonumber\\
 &\ge\frac{s^{\alpha_q}}{128m(A_q+1)}.
\end{align}
The last step uses $m^k\le2ms$. Induced edges belonging to no copy can be ignored in this lower bound. Taking complements proves the other half-volume case.
\end{proof}

With the complete frame one may always choose $q=2$. Proposition~\ref{prop:geometry} also gives the infinite-graph inequality
\begin{equation}
 |\bd_G S|\ge c_q|S|^{\alpha_q}\quad(0<|S|<\infty).
 \label{eq:infiniteiso}
\end{equation}
Indeed, choose an approximant containing $S$ and all its neighbors, of volume at least $2|S|$. The finite and infinite boundaries then agree.

\section{Cut-block geometry and address density}
\label{app:cutblocks}
This appendix verifies the geometric facts behind Sec.~\ref{sec:mechanism} and carries out the density estimate proving part~(a) of Theorem~\ref{thm:disconnected}. The complete-frame assumption is in force.

\subsection{Copies, boundary vertices, and cut blocks}
Every integer vertex on the perimeter of $[0,L^a]^2$ belongs to $V_a$. To see this on the lower side, retain all addresses whose vertical digits are zero and let the horizontal digits vary freely. The upper, left, and right sides follow by fixing the corresponding digits to $L-1$ or zero. This also proves that every corner-adjacent unit square is retained.

Distinct level-$a$ macro-squares have disjoint interiors and meet only along full sides or corners. Every later enlargement places its nonorigin copies outside the interior of the preceding origin square. Consequently later stages add no vertices to that interior, and all possible additions on its perimeter are already present. Iteration proves
\begin{equation}
 V(G)\cap[0,L^a]^2=V_a.
 \label{eq:nofill}
\end{equation}
The translated statement holds for every retained macro-copy: other copies can contribute only on its already complete perimeter. This is a geometric property of the construction, not an assumption about Gibbs boundary conditions.

At any fixed scale, a vertex is contained in at most four macro-squares and a unit grid edge in at most two. Removing their perimeters leaves disjoint vertex sets with no nearest-neighbor edges between different interiors: at a common grid line the nearest interior coordinates differ by at least two. These observations justify the flow overlap factors, the scale-localized boundary sum, and the partition-function gluing in Appendix~\ref{app:thermo}.

For the cut blocks in Eq.~\eqref{eq:cutblock}, the component $C$ is at distance at least one digit cell from the parent perimeter. Its scaled squares are therefore at distance at least $s$ from that perimeter. Squares on opposite sides of the component cannot share a side; noncontacting ones are at distance at least $s\ge3$. At a diagonal contact, any unit edge between the two squares has their common corner as an endpoint. All exits are consequently incident to $sP$, giving the full-graph bound~\eqref{eq:boundedcut}. Deleting a child corner preserves connectivity: replace passage through it by the other two sides of its retained corner unit square. For $s\ge3$ this detour avoids every other child corner. Children sharing a side retain its nonendpoint vertices, so the whole cut block remains connected. A descendant cut block lies at least three lattice spacings inside its selected ancestor child whenever its child scale is at least $L$. Its boundary edges therefore cannot be ancestor boundary edges, establishing the edge-disjointness used in both density estimates. The same construction in $G_{a+1}$ has both the cut block and its complement of unbounded volume, which obstructs every uniform positive-power relative bound when $\cA_D$ is disconnected.

\subsection{The density estimate}
Choose a uniform cell-corner label
\begin{equation}
 I=(d_1,\ldots,d_n;\epsilon),\qquad
 X(I)=\sum_{j=1}^nL^{n-j}d_j+\epsilon.
\end{equation}
Physical-vertex averages of nonnegative one- and two-point functions are bounded by four and sixteen times the corresponding label averages, respectively.

Set $k=\lfloor n/3\rfloor$ and inspect positions $k+1,\ldots,2k$ of the address. Every occurrence of a digit in $C$ supplies a set as in Eq.~\eqref{eq:cutblock}. Successive selected sets lie strictly inside the preceding selected child, so their cutsets are edge-disjoint. Apart from labels at removed ports, $X(I)$ belongs to all selected sets. The number of selections has distribution $\operatorname{Binomial}(k,\rho)$.

For Bernoulli parameter $p<1$, a selected cutset is entirely closed with probability at least $(1-p)^K$. Crossing all $r$ disjoint cutsets therefore has probability at most $[1-(1-p)^K]^r$. A vertex at a deleted port is a corner of its addressed child. Given that child, its four corners have a total of four tail labels, yielding exceptional probability at most $m^{-(n-j)}$ at position $j$. The union of these exceptions has probability at most $k/m^{n-2k}$.

Take a second independent label $I'$. Its first $k$ digits agree with those of $I$ with probability $m^{-k}$. Otherwise $X(I')$ is outside all selected sets, since they lie strictly inside the level-$k$ macro-square addressed by $I$. Averaging over labels gives Eqs.~\eqref{eq:Bdef} and \eqref{eq:pairdecay}. No independence is assumed after conditioning on the absence of label exceptions; the exceptional events are simply removed by a union bound. For connection to infinity the second label is unnecessary, giving Eq.~\eqref{eq:plusdecay}.

Since $mu_\beta\ge m-|C|\ge4L-4\ge8$ and $n-2k\ge k$, we have
\begin{equation}
 m^{-k}+k/m^{n-2k}\le(k+1)m^{-k}\le u_\beta^k.
\end{equation}
Equations~\eqref{eq:volume}, \eqref{eq:Mdecay}, and \eqref{eq:plusdecay} then give the bounds~\eqref{eq:powerbulk} with the stated constants.

\section{Finite-volume minimal-cutset counting}
\label{app:contraction}
We prove Lemma~\ref{lem:finitecuts}, explicitly recording the treatment of a nonterminal cluster larger than half the graph. Fix terminals $u,v$ in a finite connected graph $F=(W,E)$ with $N=|W|$. An inclusion-minimal $u$--$v$ cutset $\Pi$ divides $F$ into exactly two connected sides, one containing each terminal. Indeed, each edge of a minimal cutset must become a connecting edge between the terminal components when restored; a third component would have no possible incident cut edge, contradicting connectedness of $F$.

Start from singleton clusters and mark the two terminal clusters. At each step choose a nonterminal cluster of minimum vertex mass, break ties by a fixed rule, choose a boundary edge uniformly, and contract it. Preserve parallel-edge multiplicities and delete loops. A cluster that meets a terminal becomes terminal. Stop with two terminal clusters and output the original edges between them. This probability space is used only as a proof device; no simulation of the algorithm is needed.

Fix a minimal cutset $\Pi$ of size $b$. Define an auxiliary process with the same cluster-selection rule, but choose only boundary edges outside $\Pi$. It is well-defined because each nonterminal cluster lies in one connected side of $\Pi$ and that side contains a terminal. The auxiliary process always ends with output $\Pi$.

Along an auxiliary history let $m_j$ be the mass of its selected cluster, $b_j$ its total boundary size, and $a_j$ the number of incident edges in $\Pi$. The density of the same history under the original process relative to the auxiliary process is
\begin{equation}
 \prod_j(1-a_j/b_j),\qquad b_j-a_j\ge1.
 \label{eq:survival}
\end{equation}
For $m_j\le N/2$, the isoperimetric assumption gives $b_j\ge c m_j^\alpha$. With
\begin{equation}
 D_* =\max\{2/c,2\sqrt{2/c}\},
\end{equation}
one has
\begin{equation}
 -\log(1-a_j/b_j)\le D_*a_jm_j^{-\alpha/2}.
 \label{eq:cost}
\end{equation}
If $a_j\le b_j/2$, use $-\log(1-x)\le2x$. Otherwise $a_j\ge c m_j^\alpha/2$ and
\begin{align}
 -\log(1-a_j/b_j)&\le\log b_j\le\log(2a_j)\nonumber\\
 &\le2\sqrt{a_j}\le2\sqrt{2/c}\,a_jm_j^{-\alpha/2}.
\end{align}

Distribute $a_j$ over the $2b$ edge-endpoint incidences of $\Pi$. For a fixed incidence, look at successive times its containing cluster is selected. If it is selected again, it cannot have merged into a terminal; its merger partner was another nonterminal with at least its own mass. The mass therefore at least doubles between successive selections. The total small-cluster cost is at most
\begin{equation}
 \frac{2D_*}{1-2^{-\alpha/2}}\,b.
\end{equation}

If a selected cluster has mass larger than $N/2$, there is no other nonterminal cluster, since it was chosen with minimum nonterminal mass. Thus this can occur only in the final step. Its cost is bounded directly by
\begin{equation}
 \log\left(1+\frac{a_j}{b_j-a_j}\right)\le a_j\le b.
\end{equation}
This step must not use a lower bound in terms of the larger side's mass. Let
\begin{equation}
 C_* =\frac{2D_*}{1-2^{-\alpha/2}}+1.
\end{equation}
Every auxiliary history has density at least $e^{-C_*b}$ in Eq.~\eqref{eq:survival}. Hence the original algorithm outputs each prescribed $\Pi$ with probability at least $e^{-C_*b}$. Distinct outputs are disjoint events, so there are at most $e^{C_*b}$ such cutsets. Take $\Lambda_*=e^{C_*}$.

\section{Pressure, Lee--Yang, and GHS details}
\label{app:thermo}
\begin{proof}[Proof of Proposition~\ref{prop:pressure}]
Compare $G_n$ to $m$ disjoint copies of $G_{n-1}$, with $s=L^{n-1}$. Removing all macro-copy perimeter vertices from both graphs leaves the same disjoint interior graph: distinct interiors share no vertices and have no nearest-neighbor edges between them. Each perimeter has $4s$ vertices. In a degree-four graph, removing $b$ vertices changes the log partition function in absolute value by at most $bC_{\beta,h}$, where $C_{\beta,h}=\log2+\beta(4J+|h|)$. Indeed, at most $4b$ bonds are removed and the sum over the removed spins contributes a factor bounded between $2^b e^{-\beta(4J+|h|)b}$ and $2^b e^{\beta(4J+|h|)b}$. Consequently,
\begin{align}
 |\log Z_n-m\log Z_{n-1}|&\le8mL^{n-1}C_{\beta,h},\nonumber\\
 |N_n-mN_{n-1}|&\le4mL^{n-1}.
 \label{eq:pressureglue}
\end{align}
After division by $m^n$ these errors are summable, since $m\ge4L-4>L$. Thus both $m^{-n}\log Z_n$ and $m^{-n}N_n$ converge, the latter to a number in $[1,4]$. Their ratio proves pressure convergence, uniformly on compact parameter sets. The full-graph boundary of $V_n$ meets only its outer perimeter, so it has at most $16L^n$ edges. Changing to fixed plus boundary conditions changes $P_n$ by at most $16\beta J L^n/N_n\to0$.

The argument also gives a quantitative finite-volume estimate. Set $r=L/m<1$ and $\kappa=1-\log L/\log m>0$. Summing the two tails in Eq.~\eqref{eq:pressureglue} gives
\begin{equation}
 |P_n(\beta,h)-P_D(\beta,h)|
 \le\frac{12C_{\beta,h}}{1-r}\,r^n
 \le\frac{12\,4^\kappa C_{\beta,h}}{1-r}\,N_n^{-\kappa}.
 \label{eq:pressurerate}
\end{equation}
Indeed, the normalized log-partition-function tail is at most $8C_{\beta,h}r^n/(1-r)$ and the normalized volume tail is at most $4r^n/(1-r)$. Write $a_n=m^{-n}\log Z_n$, $v_n=m^{-n}N_n$, and $a,v$ for their limits. The identity $P_n-P_D=[a_n-a+P_n(v-v_n)]/v$, together with $v\ge1$ and $|P_n|\le\log2+\beta(2J+|h|)\le C_{\beta,h}$, gives the constant 12. Appendix~\ref{app:sharp} additionally gives the normalized volume exactly from the finite pattern.

The limit $P_D$ is even and convex in $h$, and is $\beta$-Lipschitz in $h$. Secant bounds for derivatives of the convex functions $P_n$ give, for fixed $h>0$,
\begin{equation}
 \begin{split}
 \beta^{-1}\partial_h^-P_D(\beta,h)
 &\le\liminf_n\overline m_n(\beta,h)\\
 &\le\limsup_n\overline m_n(\beta,h)
 \le\beta^{-1}\partial_h^+P_D(\beta,h).
 \end{split}
\end{equation}
Both outer derivatives tend to $\beta^{-1}\partial_h^+P_D(\beta,0)$ as $h\downarrow0$, proving Eq.~\eqref{eq:fieldlimits}.

In the side-connected case, spin-flip symmetry and Jensen's inequality give
\begin{align}
 \frac{Z_n(\beta,h)}{Z_n(\beta,0)}
 &=\langle\cosh(\beta hN_nM_{G_n})\rangle^{\ff}_{\beta,0}\nonumber\\
 &\ge\tfrac12\exp\!\left(\beta hN_n\langle|M_{G_n}|\rangle^{\ff}_{\beta,0}\right).
\end{align}
Equation~\eqref{eq:positivebulk} therefore yields $P_D(\beta,h)-P_D(\beta,0)\ge\beta h/2$ for $h>0$ in the low-temperature interval, and hence $m_{\rm sp}(\beta)\ge1/2$. The vanishing of $m_{\rm sp}$ in the side-disconnected case is proved in Sec.~\ref{sec:thermo} via Eqs.~\eqref{eq:fixedtail} and \eqref{eq:fieldbound}.
\end{proof}

\begin{proof}[Proof of Proposition~\ref{prop:response}]
On $H_k$ let $X$ be the magnetization per vertex at zero field. The pair bound implies $\EE X^2\ge1/2$, and spin-flip symmetry gives, with $t=\beta hF_k$,
\begin{equation}
 \overline m_{H_k}(\beta,h)
 =\frac{\EE[X\sinh(tX)]}{\EE[\cosh(tX)]}.
\end{equation}
At $t=1$, use $X\sinh X\ge X^2$ and $|X|\le1$ to obtain the lower bound $(2\cosh1)^{-1}$. Magnetization is nondecreasing in the field, since its derivative is a variance, so this bound holds for $t\ge1$.

Every level-$k$ macro-copy in $G_n$ contains a translated $H_k$. Ferromagnetic monotonicity at $h\ge0$ bounds its site magnetizations below by those of the isolated $H_k$ with free boundary~\cite{Grimmett2006}. This comparison follows by adding nonnegative bonds to the isolated subgraph, or by monotonicity of ghost connectivity. A vertex belongs to at most four such copies. Since all site magnetizations are nonnegative, summing the comparisons gives, for $n\ge k$,
\begin{equation}
 \overline m_n(\beta,h)
 \ge\frac{m^{n-k}F_k}{4N_n}\overline m_{H_k}(\beta,h)
 \ge\frac1{16}\left(\frac fm\right)^k
       \overline m_{H_k}(\beta,h).
 \label{eq:framereplication}
\end{equation}
Choose $k=\lceil\log_f[1/(\beta h)]\rceil$. Then $t\ge1$ and $(f/m)^k\ge(f/m)(\beta h)^{\xi_D}$, proving Eq.~\eqref{eq:fieldlower}. Notice that $k$ is fixed before $n\to\infty$.

Integrating the nonnegative finite-volume magnetization from zero to $h$ and applying Fatou's lemma proves Eq.~\eqref{eq:pressurelower}. Side-disconnected patterns have $m>f$, whereas $m\le L^2<f^2$ for $L\ge3$. Thus $0<\xi_D<1$. Proposition~\ref{prop:pressure} gives $\partial_h^+P_D(\beta,0)=0$. Convexity bounds $\partial_h^+P_D(\beta,h)$ below by $[P_D(\beta,h)-P_D(\beta,0)]/h$, and Eq.~\eqref{eq:responseinfinite} follows.

Finally, at zero field,
$\chi_n=\beta N_n^{-1}\sum_{x,y\in V_n}\langle\sigma_x\sigma_y\rangle^{\ff}$.
Keeping only pairs in the single embedded $H_n$ gives
$\chi_n\ge\beta F_n^2/(2N_n)\ge(\beta/8)(f^2/m)^n$.
This last estimate alone would not justify Eq.~\eqref{eq:responseinfinite}; the fixed-field argument above supplies the required order of limits.
\end{proof}

\begin{proof}[Proof of Corollary~\ref{cor:susceptibility}]
We make the analyticity step explicit because the thermodynamic limit uses a prescribed, inhomogeneous graph sequence. Write $e_n=|E(G_n)|$, $z=e^{-2\beta h}$, and factor
\begin{equation}
 Z_n(\beta,h)=e^{\beta hN_n+\beta Je_n}
             \prod_{j=1}^{N_n}(1-z/z_{n,j}).
 \label{eq:leeyangfactor}
\end{equation}
The polynomial after removal of the exponential prefactor has constant term one, and the Lee--Yang theorem gives $|z_{n,j}|=1$~\cite{LeeYang1952}. For $\operatorname{Re}h>0$, choose each logarithm by its power series in $z/z_{n,j}$. This analytic branch agrees with the real pressure on the positive real axis. Since $e_n/N_n\le2$,
\begin{equation}
 |P_n(\beta,h)|\le\beta|h|+2\beta J
             -\log(1-e^{-2\beta\operatorname{Re}h}).
 \label{eq:complexbound}
\end{equation}
Thus these analytic functions are locally uniformly bounded in the right half-plane. The real-axis pressure convergence proved above and Vitali's convergence theorem give locally uniform analytic convergence there. Cauchy's integral formula gives convergence of every field derivative, proving Eq.~\eqref{eq:ordinarychi}. Spin-flip symmetry supplies the negative real fields.

The GHS inequality gives $\partial_h^2\overline m_n(\beta,h)\le0$ for nonnegative fields~\cite{GHS1970}; a finite-graph formulation is stated in Ref.~\cite{DemboMontanari2010}, Theorem~3.2. Passing to the derivatives shows that $\chi_D$ is nonnegative and nonincreasing for $h>0$.

For the quantitative claim write $t=\beta h$, $M(t)=m_D(\beta,t/\beta)$, $c=c_D^{\rm resp}$, $B=8(1+u_\beta^{-1})$, $\xi=\xi_D$, and $\zeta=\zeta_\beta$. Equations~\eqref{eq:fieldpower} and \eqref{eq:fieldlower} give $ct^\xi\le M(t)\le Bt^\zeta$ for sufficiently small $t>0$. The component $C$ excludes all $f$ frame digits, so $u_\beta\ge1-\rho\ge f/m$. Hence $0<\zeta<\xi<1$. Extend $M$ continuously by $M(0)=0$. Concavity gives $M'(t)\le M(t)/t\le Bt^{\zeta-1}$. For the lower bound put $\lambda=(2B/c)^{1/\xi}$ and $s=\lambda t^{\zeta/\xi}$. For small enough $t$, both field bounds apply and $s>t$. The forward secant then yields
\begin{equation}
 M'(t)\ge\frac{M(s)-M(t)}{s-t}
 \ge\frac{Bt^\zeta}{s}
 =\frac B\lambda t^{-\zeta(1-\xi)/\xi}.
 \label{eq:chisecant}
\end{equation}
Since $\chi_D/\beta=M'(t)$, this proves Eq.~\eqref{eq:chipower} with $C_-=B/\lambda$ and $C_+=B$, and also proves Eq.~\eqref{eq:chidivergence}.
\end{proof}

\begin{proof}[Proof of Corollary~\ref{cor:chithreshold}]
GHS concavity gives the first limit in Eq.~\eqref{eq:chi0}. Since $m_D(\beta,0+)=0$, the mean value theorem gives the equality with the second limit, including when the limits are infinite. At fixed physical field $h>0$, increasing $\beta$ increases both the dimensionless coupling $\beta J$ and the field $\beta h$. The Griffiths inequalities imply that $\overline m_n(\beta,h)$ is nondecreasing in $\beta$~\cite{DemboMontanari2010}, Theorem~3.1. First passing to the volume limit, and then using the ratio in Eq.~\eqref{eq:chi0}, proves monotonicity of $\chi_D^0$.

For the high-temperature bound, expand each bond factor as $\cosh(\beta J)(1+t_\beta\sigma_x\sigma_y)$. The zero-field correlation numerator sums edge sets with odd-degree vertices $x,y$; its denominator sums even edge sets. For $x\ne y$, deterministically select a simple $x$--$y$ path in each numerator edge set and remove it. The even remainder and the path reconstruct the original edge set. Dropping their disjointness constraint bounds the correlation by the sum of $t_\beta^{|\gamma|}$ over simple paths $\gamma$ from $x$ to $y$. Degree four permits at most $4\cdot3^{\ell-1}$ paths of length $\ell\ge1$ starting at $x$. Summing over $y$, including the diagonal contribution one, bounds $\chi_n(\beta,0)$ by the right side of Eq.~\eqref{eq:chihight}. GHS gives the same bound for $\chi_n(\beta,h)$ at $h\ge0$. Take $n\to\infty$ at fixed $h>0$ using Eq.~\eqref{eq:ordinarychi}, then let $h\downarrow0$. Monotonicity and Corollary~\ref{cor:susceptibility} give the threshold assertions.
\end{proof}

\section{Passage to graph balls}
\label{app:balls}
Let $o=(0,0)$ and $R_n^*=\max_{v\in V_n}d_{G_n}(o,v)$. The digit contact graph has a simple path through at most $m$ cells from the origin cell to any target cell. Shared corners can serve as transfer points. Within each macro-copy of side $L^{n-1}$, its complete perimeter joins any two corners in at most $2L^{n-1}$ steps. Consequently
\begin{equation}
 R_n^*\le2mL^{n-1}+R_{n-1}^*\le C_D L^n,
 \qquad C_D=\frac{2m}{L-1}.
\end{equation}
Full frames also give $V(G)\cap[0,L^h]^2=V_h$.

Fix a center $z$ and put $a=d_G(o,z)$,
\begin{equation}
 s_D=\lceil\log_L(2C_D L)\rceil,\qquad
 h=\lceil\log_L(R+a)\rceil.
\end{equation}
For sufficiently large $R\ge3a$, unit coordinate increments give $B_G(z,R)\subset V_h$, while
\begin{equation}
 C_D L^{h-s_D}\le\tfrac12(R+a)\le R-a
\end{equation}
gives $V_{h-s_D}\subset B_G(z,R)$. Thus
\begin{equation}
 V_{h-s_D}\subset B_G(z,R)\subset V_h.
 \label{eq:sandwich}
\end{equation}
Since $N_{j+1}\le mN_j$, the smaller approximant occupies at least $m^{-s_D}$ of the ball, and $N_h/|B_G(z,R)|\le m^{s_D}$.

In the side-connected case, keep only pairs in the smaller approximant. Their free-boundary correlations remain at least $1/2$ in the induced ball by Eq.~\eqref{eq:comparison} and the internal Bernoulli bound. Throughout the same sufficiently low-temperature interval this gives
\begin{equation}
 \liminf_{R\to\infty}\langle|M_{B_G(z,R)}|\rangle^{\ff}
 \ge\frac1{2m^{2s_D}}>0
\end{equation}
In the disconnected case, Eq.~\eqref{eq:pairdecay} controls connections in the entire infinite graph. By Eq.~\eqref{eq:sandwich}, the ball's averaged pair connection probability is at most $16m^{2s_D}\mathcal B_h(p)$, which tends to zero. Random-cluster comparison then proves vanishing free bulk absolute magnetization on balls. The single-point bound~\eqref{eq:plusdecay} proves vanishing average plus magnetization there as well. This argument applies to any fixed center, and more generally to sequences sandwiched between approximants a bounded number of scales apart.

\section{Exact volume formula and sharp exponents under sparse-row conditions}
\label{app:sharp}
\subsection{An exact vertex-count formula}
Let $a_D$ be the number of edges of the finite side-adjacency graph $\cA_D$, and set $b_D=4m-N_1-a_D$. Then
\begin{align}
 N_n&=mN_{n-1}-a_D L^{n-1}-b_D\quad(n\ge1),\label{eq:volrec}\\
 N_n&=\nu_Dm^n+\frac{a_D}{m-L}L^n+\frac{b_D}{m-1},\label{eq:volexact}\\
 \nu_D&=4-\frac{a_D}{m-L}-\frac{b_D}{m-1}\in[1,4].\nonumber
\end{align}
For the proof, put $s=L^{n-1}$ and first count vertices with multiplicity in the $m$ children. Each shared side has $s-1$ noncorner integer vertices, each counted twice, producing an excess of $a_D(s-1)$. At a macro-grid corner $z$, let $r_z$ be the number of incident retained digits. The excess there is $(r_z-1)_+$. All macro-corners of retained children occur, and hence
\begin{equation}
 \sum_z(r_z-1)_+=4m-N_1.
\end{equation}
Subtracting these overlap counts gives Eq.~\eqref{eq:volrec}. Solving with $N_0=4$ yields Eq.~\eqref{eq:volexact}; the bounds on $\nu_D$ follow from Eq.~\eqref{eq:volume}. Neither identity requires side connectivity.

\subsection{Sparse rows and columns}
Proposition~\ref{prop:geometry} provides a lower bound for all side-connected full-frame patterns. Additional sparse directions give matching upper bounds, inspired by the self-similar sparse cuts in Ref.~\cite{GibsonPivarski2010}, Lemma~4.1; the argument below treats the corner-vertex induced graph explicitly.

Write $\mathsf I(\gamma)$ for the existence of a uniform constant in Eq.~\eqref{eq:relative} with exponent $\gamma$. Define the optimal uniform relative exponent by
\begin{equation}
 \alpha_{\rm rel}=\sup\{\gamma>0:\mathsf I(\gamma)\}.
\end{equation}
Also define
\begin{equation}
 j_G(t)=\sup_{0<|A|\le t}\frac{|A|}{|\bd_G A|},\qquad t\ge1.
\end{equation}

\begin{proposition}
\label{prop:sharp}
Under the full-frame and side-connectivity assumptions, suppose there are at least $q\ge2$ complete rows and columns. If an interior row $r\in\{1,\ldots,L-2\}$ contains exactly $q$ retained digits, then $\alpha_{\rm rel}=\log q/\log m$. If an interior column also contains exactly $q$ retained digits, then
\begin{equation}
 j_G(t)\asymp t^{1-\log q/\log m},\qquad
 \operatorname{Dim}_{\iso}G=\frac{\log m}{\log m-\log q}.
 \label{eq:sharp}
\end{equation}
The dimension uses the convention $|\bd_G A|\ge c|A|^{(d-1)/d}$ for all finite nonempty $A$.
\end{proposition}

\begin{proof}
Write $w_j=|\{i:(i,j)\in D\}|$ and set
\begin{equation}
 b_n=r(1+L+\cdots+L^{n-1}),\qquad
 S_n=\{v\in V_n:v_2\le b_n\}.
\end{equation}
Both sides contain an entire level-$(n-1)$ copy, because $L^{n-1}\le b_n<(L-1)L^{n-1}$. Hence their sizes are at least $m^{n-1}$.

The number of retained unit cells whose bottom coordinate has base-$L$ digits $u_0,\ldots,u_{n-1}$ is $\prod_j w_{u_j}$. The cell row $b_n$ therefore contains $q^n$ cells. Subtracting one changes only the last digit $r$ to $r-1$, without borrowing, so row $b_n-1$ contains at most $Lq^{n-1}$ cells. Every vertex at height $b_n$ is a corner of a cell in one of these two rows. Counting two vertices per cell gives at most $2(q+L)q^{n-1}\le4Lq^{n-1}$ vertices at that height. Each crossing edge of $S_n$ is a vertical edge with a distinct lower endpoint there. Thus
\begin{equation}
 |\bd_{G_n}S_n|\le4Lq^{n-1}.
\end{equation}
This counts all induced edges, without assuming that every such edge is the side of a retained cell. Any uniform relative exponent $\gamma>\log q/\log m$ would require $c m^{(n-1)\gamma}\le4Lq^{n-1}$ for all $n$, a contradiction. Proposition~\ref{prop:geometry} supplies the matching lower bound.

If an interior column $c$ is also sparse, put $a_n=c(1+L+\cdots+L^{n-1})$ and
\begin{equation}
 A_n=V(G)\cap([0,a_n]\times[0,b_n]).
\end{equation}
Full frames imply $V(G)\cap[0,L^n]^2=V_n$. Moreover $a_n,b_n\le L^n-2$, so every neighbor of $A_n$ is still in this box. The only cut edges leave its upper and right sides. Applying the preceding count in both directions yields
\begin{equation}
 m^{n-1}\le|A_n|\le4m^n,\qquad
 |\bd_G A_n|\le8Lq^{n-1}.
 \label{eq:sharpsets}
\end{equation}
This additional enclosure is necessary: the finite horizontal cut alone does not control extra boundary edges in the infinite graph.

Equation~\eqref{eq:infiniteiso} bounds $j_G(t)$ above by $c_q^{-1}t^{1-\alpha_q}$. For $t\ge4m$, choose $n\ge1$ with $4m^n\le t<4m^{n+1}$ and use $A_n$ in Eq.~\eqref{eq:sharpsets}. Then
\begin{equation}
 j_G(t)\ge\frac1{8L}\left(\frac mq\right)^{n-1}
 \ge\frac{t^{1-\alpha_q}}{8L\,4^{1-\alpha_q}(m/q)^2}.
\end{equation}
A singleton handles bounded $t$. The same witnesses exclude any larger infinite-graph power exponent, proving the dimension formula.
\end{proof}

For Fig.~\ref{fig:patterns}(b), add to the $7\times7$ frame the digits
\begin{equation}
 (1,2),(2,2),(1,4),(2,4),(3,4),(3,3).
\end{equation}
All added digits connect by sides to the frame, $m=30$, and the only complete rows and columns are the two exterior ones. Row 1 and column 4 each retain exactly two cells. Thus
\begin{equation}
 \alpha_{\rm rel}=\frac{\log2}{\log30},\qquad
 j_G(t)\asymp t^{\log15/\log30}.
\end{equation}
The $2\times2$ block at $(2,2)$ contains only cells $(2,2)$ and $(3,3)$, violating non-diagonality. Reflection sends $(1,2)$ to the absent digit $(5,2)$, violating full square symmetry. The original hypotheses of Ref.~\cite{GibsonPivarski2010} therefore do not directly apply.

\end{document}